\documentclass[journal]{IEEEtran}
\usepackage[cmex10]{amsmath}
\usepackage{graphicx,amssymb,amsthm,comment,bm,cite,url}
\usepackage{color}
\usepackage{boldline}
\usepackage{algorithm,algorithmic}
\usepackage{multirow}
\usepackage{multirow}
\usepackage{adjustbox}
\usepackage{booktabs}
\usepackage{colortbl,array,xcolor}
\usepackage{comment}
\usepackage{pifont}
\usepackage{xcolor}
\allowdisplaybreaks

\definecolor{color1}{rgb}{0.957,0.8,0.8}
\definecolor{color2}{rgb}{0.988,0.898,0.804}
\definecolor{color3}{rgb}{1.0,0.949,0.8}
\definecolor{color4}{rgb}{0.851,0.918,0.827}
\definecolor{color5}{rgb}{1,1,1}

\newcommand{\refeq}[1]{Eq. (\ref{eq:#1})}
\newcommand{\refeqs}[2]{Eqs. (\ref{eq:#1}) and (\ref{eq:#2})}

\newcommand{\refsec}[1]{Section \ref{sec:#1}}
\newcommand{\refsubsec}[1]{Section \ref{subsec:#1}}

\newcommand{\reffig}[1]{Fig. \ref{fig:#1}}

\newcommand{\refalgo}[1]{Algorithm \ref{algo:#1}}

\def\Vec#1{\boldsymbol{\mathbf{#1}}}

\def\toprule{\noalign{\hrule height 1.2pt}}
\def\bottomrule{\noalign{\hrule height 1.2pt}}
\def\midrule{\noalign{\hrule height 1.0pt}}

\ifCLASSINFOpdf
\else
\fi

\begin{document}

\title{
AccentGrad:
Diffusion-Based 
Accent Conversion
with Density Ratio Guidance
and 
Phonetic
Embedding Conversion
}

\author{Hirokazu~Kameoka,~
Takuhiro Kaneko,
Kou Tanaka,
and 
Yuto Kondo%
\thanks{H. Kameoka, T. Kaneko, K. Tanaka, 
and Y. Kondo are with NTT, Inc., Atsugi, Kanagawa, 243-0198 Japan (e-mail: hirokazu.kameoka@ntt.com).
}
}

%



\maketitle

\begin{abstract}
Accent conversion (AC), which modifies accent-related pronunciation
characteristics while preserving linguistic content and speaker
identity, has potential applications in pronunciation training,
personalized speech synthesis, and movie dubbing.
This paper addresses reference-free accent conversion (AC), which aims 
to modify the accent of an input utterance toward a specified target 
accent while preserving its linguistic content and speaker identity, 
without requiring target-accent reference speech at inference time.
We focus on a non-parallel training setting, where no paired source- 
and target-accent utterances are required.
To achieve reference-free AC in this setting, we propose AccentGrad, 
a diffusion-based AC framework that explicitly controls accent characteristics 
at both the distribution and representation levels.
The first key idea is density ratio guidance, in which speech samples 
with the target accent are treated as positive examples and those with 
non-target accents as negative examples. The reverse diffusion process 
is guided toward a distribution obtained by weighting the overall data 
distribution by the density ratio between the positive and negative distributions, 
thereby emphasizing target-accent characteristics 
while suppressing non-target-accent characteristics.
The second key idea is phonetic embedding conversion (PEC), which transforms the 
phonetic embedding sequence used to condition the diffusion model so that it more 
strongly reflects the target accent while preserving linguistic content.
Experimental evaluations across multiple speakers and conversion
directions demonstrate 
the effectiveness of AccentGrad in modifying
accent characteristics.
Ablation studies show the benefits of the individual design
components, although improvements are not consistent across accent
recognition measures and are sometimes accompanied by a slight
increase in character error rate.
Comparisons with parallel and non-parallel AC baselines, as well
as modern zero-shot VC systems, further demonstrate the effectiveness
of the proposed approach 
while revealing remaining trade-offs
in speaker identity and linguistic content preservation.
\end{abstract}


%
\IEEEpeerreviewmaketitle

\section{Introduction}
\label{sec:intro}

In this paper, we use the term \textit{accent} to refer to systematic
variation in pronunciation associated with a speaker's linguistic,
regional, or social background~\cite{Laver1994}.
Such accent variation occurs among both first-language (L1) and
second-language (L2) speakers.
For example, speakers may exhibit different L1 varieties of English,
while the pronunciation of L2 English speakers may additionally
reflect characteristics associated with their first-language
background.
Accent differences may manifest at multiple linguistic levels.
They can involve continuous phonetic differences, such as vowel
quality or consonant realization, as well as phonological differences
such as segmental insertions or deletions and category mergers or
splits. Accents may also differ in prosodic characteristics, including
stress, rhythm, and intonation.
Accent Conversion (AC) refers to the task of automatically transforming
such accent-related pronunciation characteristics while maintaining
both the linguistic content and the unique vocal identity of the speaker.
This technology has the potential to mitigate communication difficulties 
caused by accent variations.
In the case of L2 speakers, AC may also serve as a valuable tool for
pronunciation training and language learning support.
Beyond this, AC technology holds promise for a variety of 
other applications, such as personalized text-to-speech (TTS) synthesis, 
movie dubbing, and enhancing the performance of automatic speech recognition 
(ASR) systems.
{
Throughout this paper, we use the term ``accent conversion''
to encompass both L1 and L2 accent variation.
}

An early line of research in AC framed the problem as converting the voice 
characteristics of a reference utterance spoken with the target accent into 
those of the source-accent speaker, while retaining the target accent 
features \cite{Zhao2019,Li2020,Ding2022}. However, because this approach 
relies on the availability of a reference sample exhibiting the desired accent, 
it cannot be utilized in scenarios where such reference speech is absent, 
thereby restricting its practical applicability.

To overcome this limitation, reference-free approaches have been proposed, 
in which the conversion process operates without relying on any reference 
speech \cite{Zhao2021,Huang2023,Quamer2022,Zhang2025,Jin2023,Anastassiou2024,Jia2024}. 
One such approach addresses the AC task through a methodology analogous to that 
of voice conversion (VC). In the conventional VC framework, a typical strategy 
involves learning a conversion function from parallel data, paired utterances 
containing identical linguistic content spoken by both the source and target 
speakers. By analogy, in the AC context, this would entail learning a mapping 
function from parallel utterance pairs spoken in the source and target accents.
A key distinction between VC and AC, however, lies in the practical challenge of 
assembling such parallel datasets for AC. It is generally infeasible to obtain 
recordings of the same linguistic content produced by the same individual in both 
accents. As a workaround, one possible strategy is to generate pseudo-parallel data 
by employing a VC technique to convert the speech of a target-accent speaker 
(who differs from the source-accent speaker) into the voice characteristics of the 
source-accent speaker. This process yields paired utterances that share the same 
voice identity but differ in accent, one representing the source accent and the 
other the target accent.
However, even when parallel data are available, a key challenge has been that 
simply applying approaches successful in the VC task does not necessarily yield 
satisfactory performance in the AC task. In fact, we previously attempted to 
address the AC task as part of our VC research \cite{Kaneko2017}, but found it to 
be considerably more challenging than VC.
Under these circumstances, recent studies on VC using sequence-to-sequence (S2S) 
models have suggested that S2S models possess the ability to flexibly modify not 
only voice timbre but also prosody and accent, raising expectations that such 
approaches may be promising for AC \cite{Kameoka2020_ConvS2S-VC}.
This capability arises from their autoregressive (AR) architecture, which 
effectively models long-term temporal dependencies within the input sequence. 
Consequently, by training an S2S model on the pseudo-parallel data described above, 
it becomes possible to construct an AC model that alters the accent of the source 
speech while retaining the speaker's original voice characteristics \cite{Zhao2021}.
A variation of this approach has also been explored, in which the order of applying 
VC techniques is reversed \cite{Huang2023}:
an S2S model is first trained on parallel data of source- and target-accent utterances 
from different speakers and, during inference, converts input speech into that of 
the target speaker, altering both voice and accent. A subsequent VC step then restores 
the original speaker's vocal characteristics, producing speech that retains the source 
identity while adopting the target accent.

Although these reference-free approaches eliminate the need for reference speech, they 
inherently require passing through two conversion models in the overall pipeline, one 
of which involves synthetic, rather than natural, speech during training. Consequently, 
the resulting speech quality tends to be degraded due to the accumulation of artifacts 
introduced by multiple transformation stages.

A promising direction for addressing this issue is the use of bottleneck features 
(BNFs) extracted from an ASR system \cite{Quamer2022}. BNFs are expected to encapsulate 
information corresponding primarily to linguistic content and pronunciation-related 
characteristics, while excluding a substantial amount of speaker-specific timbre 
information. Thus, by extracting BNFs in advance from parallel utterances of speakers 
with different accents, one can construct parallel BNF representations for source and 
target accents. These features can then be used to train an S2S model, which predicts 
target-accent BNFs from source-accent BNFs. Combined with a downstream decoder that 
generates either mel-spectrograms or waveforms directly from BNFs, this framework 
offers a viable means of achieving AC.

Another approach is to learn discrete speech representations from
self-supervised speech features rather than relying on ASR-derived
BNFs.
In Vevo~\cite{Zhang2025}, discrete representations are obtained by
vector quantization of HuBERT features, with the codebook size used
to control the information retained in the representation.
Vevo then employs autoregressive modeling for content--style
generation and flow matching for acoustic generation.

These previous studies highlight two practically important requirements
for AC: avoiding the need for a target-accent reference utterance at
inference time and avoiding reliance on parallel or pseudo-parallel
source--target accent data during training.
The latter is particularly important for scalability, because obtaining
speech from the same speaker and with the same linguistic content in
multiple accents is generally difficult.
Accordingly, the central question addressed in this work is how to
achieve reference-free AC using only non-parallel multi-accent speech
data while preserving linguistic content and speaker identity.

Diffusion-based generative modeling provides an attractive framework
for addressing this problem.
Motivated by our previous findings that diffusion-based VC models 
\cite{Kameoka2024_VoiceGrad,Kameoka2025} offer conversion flexibility 
comparable to S2S models while remaining trainable in nonparallel settings, 
we investigate whether their distribution-modeling 
capability can be exploited to realize reference-free, non-parallel AC. 
As the technical basis for this investigation, we build on our earlier 
diffusion-based VC method, LatentVoiceGrad \cite{Kameoka2025}.

LatentVoiceGrad is an approach that models the latent representation of 
mel-spectrograms, obtained through a speaker-independent undercomplete 
autoencoder, using a diffusion model \cite{Ho2020}. A score network is 
trained on speech from many speakers while being conditioned on both 
speaker embeddings and phonetic embedding sequences. During inference, 
the trained score network is conditioned on the target-speaker embedding 
and the phonetic embedding sequence derived from the input utterance. 
Together with the autoencoder, it is then used to transform the input 
mel-spectrogram into one that resembles the target speaker's voice.

A key strength of diffusion models, setting them apart from other 
generative frameworks, lies in their iterative refinement of samples in 
a stochastic, gradient-descent-like manner, guided by the score function, 
i.e., the gradient of the log-probability of the target data distribution. 
This property allows generated samples to be steered toward desired 
characteristics through appropriate manipulation of the score function.
In the context of AC, the target characteristic is the desired accent.
This property naturally raises the possibility of controlling accent at
the level of the learned speech distribution by explicitly steering the
reverse diffusion process toward a target-accent distribution.
{
Building on the LatentVoiceGrad framework, we investigate
this possibility by developing a method for guiding
the reverse diffusion process to produce speech that
reflects a specified accent.
}
The central idea is to bias the sampling procedure using the density 
ratio between distributions of feature sequences for target-accent and 
non-target-accent speech. Since this guidance is distribution-based, the 
approach supports training in non-parallel settings.
We refer to this mechanism as density ratio guidance (DRG).

In LatentVoiceGrad, the score network is conditioned on a phonetic embedding 
sequence expressed as a BNF representation. However, prior BNF-based 
AC studies indicate that BNFs often capture not only 
phonetic content but also residual accent cues. Consequently, directly 
conditioning the score network on BNFs extracted from the input speech 
may cause the original accent to persist in the converted output due to 
this entanglement. To disentangle these factors, we incorporate an additional 
VAE-based transformation module, trainable without parallel data, that 
reshapes the phonetic embedding sequence into one that more faithfully 
reflects the target accent before the conversion process begins.
We refer to this mechanism as phonetic embedding conversion (PEC).
Thus, AccentGrad approaches AC from two complementary directions:
DRG explicitly controls the distribution followed by the generated
acoustic representation, while PEC modifies the phonetic conditioning
representation in which source-accent cues may remain.

The main contributions of this work are summarized as follows:
\begin{itemize}
    \item We propose AccentGrad, a diffusion-based framework for
    reference-free AC that can be trained using non-parallel
    multi-accent speech data without requiring paired source--target
    accent utterances.
    \item We introduce DRG to explicitly steer the reverse diffusion
    process toward a target-accent distribution and PEC to transform
    phonetic conditioning features toward the desired accent.
    \item We extensively evaluate AccentGrad across multiple source
    speakers and conversion directions using objective and subjective
    measures of accent conversion, speaker preservation, intelligibility,
    speech quality, and prosody. We additionally investigate
    computational efficiency, compare DRG with classifier-free guidance,
    and examine the benefit of performing diffusion in the latent space
    rather than directly in the mel-spectrogram domain.
\end{itemize}

The remainder of this paper is organized as follows. \refsec{related} reviews recent related work on AC. \refsec{preliminaries} presents background material relevant to the main ideas of this paper. \refsec{proposed} describes the proposed method, and \refsec{experiments} reports the experimental evaluation.

\section{Related Work}
\label{sec:related}

AC requires modifying pronunciation-related
characteristics while preserving linguistic content and speaker
identity. Existing approaches differ in how these factors are
represented and manipulated, as well as in the supervision required
for learning the conversion. From these perspectives, prior AC
methods can broadly be characterized by three technical aspects:
(1) the representation in which accent manipulation is performed, such as acoustic, phonetic, or discrete representations,
(2) the supervision required for training, including parallel, pseudo-parallel, and non-parallel data, and
(3) the generation architecture used to render the converted representation into speech.
These aspects are not mutually exclusive categories, but provide
complementary viewpoints for understanding the relationship among
existing methods.

A major line of research performs accent manipulation through
phonetic or pronunciation-related intermediate representations.
BNFs extracted from pretrained ASR systems are particularly useful
for this purpose because they largely suppress speaker-dependent
timbre while retaining linguistic and pronunciation-related
information. Quamer et al.~\cite{Quamer2022}, for example, perform
AC by learning a sequence-to-sequence mapping between
BNF sequences corresponding to source and target accents. Such a
mapping can effectively modify pronunciation characteristics, but
requires parallel or pseudo-parallel source--target representations
for training. Jin et al.~\cite{Jin2023} instead first obtain symbolic
text predictions from a pretrained ASR model and transform them into
pronunciation features conditioned on a target accent identifier.
The resulting pronunciation features are fused with acoustic features
extracted from the input speech, and a HiFi-GAN decoder
\cite{Kong2020} directly synthesizes the output waveform. These
approaches demonstrate that manipulating pronunciation-related
representations is effective for AC, while also illustrating the
importance of how linguistic content and accent information are
separated in the intermediate representation.

Another line of work employs more general speech representations to
control accent together with other speech attributes. Anastassiou
et al.~\cite{Anastassiou2024} proposed VoiceShop, a versatile
speech-to-speech framework for modifying multiple speaking styles,
including accent. VoiceShop uses synthetic utterances generated by a
commercial TTS system to construct training examples with identical
linguistic content but different styles. An S2S model first converts
BNFs into style-modified representations, after which a diffusion
model generates mel-spectrograms from the converted BNFs. Thus,
although diffusion is used for acoustic generation, the modification
of accent itself is primarily performed by the preceding BNF
conversion stage. Jia et al.~\cite{Jia2024} proposed a neural
audio-codec-based approach in which a Convert module transforms
discrete semantic tokens and a subsequent Speak module synthesizes
speech from the transformed tokens. Both modules are implemented using 
autoregressive decoder-only Transformer models, 
{ making this a recent example of
non-diffusion-based AC}. These systems
illustrate a broader trend toward controlling accent as one of several
speech attributes through learned intermediate representations.

More recently, approaches based on self-supervised speech
representations and discrete tokenization have enabled AC without
explicitly paired source--target accent utterances. 
For example, Vevo~\cite{Zhang2025} learns discrete content and
content--style representations by applying VQ-VAE tokenization with
different codebook sizes to self-supervised HuBERT representations.
Its generation framework then employs an autoregressive Transformer
for content--style modeling and a flow-matching Transformer for
acoustic modeling.
By controlling the information retained in these representations,
Vevo enables controllable speech generation from non-parallel
training data and has demonstrated strong accent conversion
performance.
More recently, Vevo2~\cite{Zhang2026} extends this
representation-factorization approach to a unified framework for
controllable speech and singing voice generation, enabling flexible
control of content, prosody, style, and timbre.
This development further demonstrates the effectiveness of
disentangling different speech attributes in learned representations
for flexible voice generation and conversion.
This is particularly relevant to the present
work because it shows that the requirement for parallel or
pseudo-parallel accent pairs can be removed by appropriately
factorizing the information contained in speech representations.

In parallel, powerful zero-shot VC systems have also become
relevant to AC, even when AC is not their primary
design objective. Seed-VC \cite{Liu2024SeedVC}, for example, is a
zero-shot VC framework that uses a diffusion Transformer together
with in-context conditioning on reference speech to transfer 
speaker and other speech characteristics from an unseen target speaker. 
Its training strategy additionally employs an external timbre shifter to mitigate
source-timbre leakage and reduce the mismatch between training and
inference. Although Seed-VC is designed primarily for VC
rather than explicit accent control, its strong ability to reproduce
attributes of the reference speech makes it a relevant baseline for
evaluating whether modern zero-shot VC systems can implicitly transfer
accent characteristics as well. Unlike AccentGrad, however, such a
system requires reference speech from a target speaker at inference
time and does not explicitly control accent independently of the other
characteristics conveyed by that reference.

Accent control has also been extensively studied in TTS, where the
objective is to synthesize speech with a specified accent from text.
Although accented TTS differs from AC in that AC transforms an
existing speech utterance while seeking to preserve its linguistic
content and speaker identity, both tasks require modeling and
controlling accent-related pronunciation characteristics.
For example, Liu et al.~\cite{Liu2024} proposed a
controllable accented TTS framework that models both phonetic and
prosodic accent variations and enables explicit control of accent
intensity.
Zhang et al.~\cite{Zhang2023} investigated zero-shot
multi-speaker, multi-accent TTS, enabling accented speech generation
for unseen speakers.
More recently, Zhou et al.~\cite{Zhou2026} introduced
multi-scale accent modeling at both utterance and phoneme levels,
together with speaker--accent disentanglement for independent control
of speaker identity and accent.
These studies demonstrate that accent control involves not only
speaker-independent representation of accent but also modeling of
phonetic and prosodic variations at different levels.

Diffusion models have also been investigated for accent modeling and
conversion.
Deja et al.~\cite{Deja2023} proposed a diffusion-based multi-speaker,
multi-accent TTS system based on Grad-TTS and further extended it to
accent conversion.
Their conversion method uses saliency maps to identify and remove
source-accent-related features and replaces them with target-accent
characteristics through the diffusion process, enabling direct accent
conversion without requiring phonetic or textual information at
inference time.

The above approaches reveal two major strategies for controlling
accent. One is to learn an explicit transformation of an intermediate
representation, such as BNFs, pronunciation features, or discrete
speech tokens, toward the desired accent. The other is to disentangle
accent-related information from linguistic content and other speech
attributes so that these factors can be independently controlled.
These strategies have substantially advanced accent control in speech
generation and conversion, although individual methods differ in
whether parallel training data or reference speech is required.

Against this background, AccentGrad combines distribution-level
and representation-level accent control within a latent
diffusion-based framework.
{
Through DRG, AccentGrad uses score functions learned from
non-parallel multi-accent speech to steer the reverse diffusion
process toward a target-accent distribution.
}
At the same time, because the phonetic conditioning representation
itself may retain source-accent information, PEC is used to transform
this representation toward the target accent.
AccentGrad therefore combines distribution-level accent control
through DRG with representation-level accent control through PEC.
Unlike methods requiring explicit source--target accent pairs, both
components can be trained from non-parallel multi-accent speech,
enabling reference-free AC without paired source--target accent
utterances.

\section{Preliminaries}
\label{sec:preliminaries}

In this section, we begin by reviewing diffusion models, the foundation of our approach, then describe VoiceGrad as an application of diffusion models to VC, and finally provide an overview of LatentVoiceGrad, which constitutes the core of the proposed method.

\subsection{Diffusion Models}
\label{subsec:dpm}

Diffusion probabilistic models \cite{Ho2020}, commonly referred to simply as diffusion models, are generative models that synthesize data by running a diffusion process in reverse. In the forward direction, this diffusion process incrementally perturbs clean data through a series of noise-injection steps, each producing a progressively more corrupted sample. The generative mechanism is then realized as the reverse of this corruption process, typically implemented using a neural network trained to predict or remove the noise added at each diffusion step.

Let $\Vec{x}_0$ denote a sample drawn from the target data distribution $p_{\rm data}(\Vec{x}_0)$, where each element is normalized to have zero mean and unit variance.
In diffusion models, the progressively noised versions of $\Vec{x}_0$ across timesteps $l=1,\ldots,L$, denoted by $\Vec{x}_{1:L} = \{ \Vec{x}_1, \ldots, \Vec{x}_L \}$, are treated as latent variables. The objective is to learn a generative model $p_{\Vec{\theta}}(\Vec{x}_0)$ that approximates $p_{\rm data}(\Vec{x}_0)$, i.e., $p_{\Vec{\theta}}(\Vec{x}_0) \approx p_{\rm data}(\Vec{x}_0)$, by defining a joint distribution $p_{\theta}(\Vec{x}_{0:L})$, where $\theta$ denotes the set of model parameters.
Here, the notation $\Vec{x}_{i:j}$ refers to the collection $\{\Vec{x}_i,\ldots, \Vec{x}_j\}$.
Since the marginal likelihood $p_{\Vec{\theta}}(\Vec{x}_0)$ can be expressed as 
$p_{\theta}(\Vec{x}_0)=\int p_{\theta}(\Vec{x}_{0:L}) \mbox{d}\Vec{x}_{1:L}$,
a variational lower bound on the log-marginal likelihood $\log p_{\theta}(\Vec{x}_0)$ can be derived as 
\begin{align}
\mathcal{L}(\theta) = 
\mathbb{E}_{\Vec{x}_0\sim p_{\rm data}(\Vec{x}_0), \Vec{x}_{1:L}\sim q(\Vec{x}_{1:L}|\Vec{x}_0)} 
\left[
\log
\frac{q(\Vec{x}_{1:L}|\Vec{x}_0)}{p_{\theta}(\Vec{x}_{0:L})}
\right],
\label{eq:elbo}
\end{align}
using an arbitrary auxiliary distribution $q(\Vec{x}_{1:L}|\Vec{x}_0)$. 
The first key idea of diffusion models is to model the auxiliary distribution as a Markov chain of the form 
$q(\Vec{x}_{1:L}|\Vec{x}_0)= \prod_{l=1}^{L} q(\Vec{x}_{l}|\Vec{x}_{l-1})$, 
where each conditional distribution $q(\Vec{x}_l|\Vec{x}_{l-1})$ represents a diffusion step, given by 
$\mathcal{N}(\Vec{x}_{l};\sqrt{1-\beta_l}\Vec{x}_{l-1}, \beta_l\Vec{I})$.
Here, $\mathcal{N}(\cdot)$ denotes a Gaussian distribution, and $q(\Vec{x}_l | \Vec{x}_{l-1})$ is a Gaussian with mean $\sqrt{1 - \beta_l} \Vec{x}_{l-1}$ and variance $\beta_l$. Consequently, $q(\Vec{x}_{1:L} | \Vec{x}_0)$ corresponds to a forward process in which $\Vec{x}_{l-1}$ is iteratively scaled by $\sqrt{1 - \beta_l}$ and perturbed with Gaussian noise of variance $\beta_l$ at every timestep.
Note that $\beta_{1:L}=\{\beta_1,\ldots,\beta_L\}$ are hyperparameters that can be chosen arbitrarily.
By exploiting the fact that a sum of Gaussian random variables is itself Gaussian, it is important to note that 
$q(\Vec{x}_l | \Vec{x}_0)$,
the distribution of the diffused data at an arbitrary time step $l$, 
can be analytically derived from these conditional distributions as
$q(\Vec{x}_{l} | \Vec{x}_0) = \mathcal{N}( \Vec{x}_{l}; \sqrt{\bar{\alpha}_l} \Vec{x}_0, (1-\bar{\alpha}_l) \Vec{I})$,
where $\alpha_l = 1-\beta_l$ and $\bar{\alpha}_l = \prod_{s=1}^{l} \alpha_s$.
Equivalently, by introducing a standard Gaussian noise variable $\Vec{\epsilon}\sim \mathcal{N}(\Vec{0}, \Vec{I})$,
$\Vec{x}_l$ admits the reparameterized form $\Vec{x}_l(\Vec{x}_0, \Vec{\epsilon})=\sqrt{\bar{\alpha}_l}\Vec{x}_0 + \sqrt{1-\bar{\alpha}_l}\Vec{\epsilon}$.

The second key idea is that the joint distribution 
$p_{\theta}(\Vec{x}_{0:L})$ is similarly modeled in a Markov-chain form,
$p_{\theta}(\Vec{x}_{0:L}) = p_{\theta}(\Vec{x}_L)\prod_{l=1}^{L} p_{\theta}(\Vec{x}_{l-1} | \Vec{x}_l)$.
Here, 
$p_{\Vec{\theta}}(\Vec{x}_{L})$
is a predefined distribution (e.g., standard Gaussian), 
and each conditional distribution 
$p_{\theta}(\Vec{x}_{l-1} | \Vec{x}_l)$ 
represents a reverse diffusion step, given by
$\mathcal{N}(\Vec{x}_{l-1}; \Vec{\mu}_{\theta}(\Vec{x}_l, l), \nu_l^{2}\Vec{I})$,
where $\nu_l$ denotes the predefined standard deviation
of the Gaussian distribution at diffusion step $l$.
Accordingly, by modeling $\Vec{\mu}_{\theta}(\Vec{x}_l, l)$ as the output of a neural 
network parameterized by $\Vec{\theta}$ that takes $\Vec{x}_l$ and $l$ as inputs, 
maximizing \refeq{elbo} with respect to $\Vec{\theta}$ corresponds to fitting the 
generative model $p_{\Vec{\theta}}$ to the target data distribution $p_{\rm data}$.

Expanding the variational lower bound given in \refeq{elbo}, it can be shown that 
maximizing \refeq{elbo} is equivalent to minimizing a sum of mean squared errors between 
$\Vec{\mu}_{\theta}(\Vec{x}_l(\Vec{x}_0, \Vec{\epsilon}), l)$ and $\frac{1}{\sqrt{\alpha_l}}(\Vec{x}_l(\Vec{x}_0, \Vec{\epsilon}) - \frac{\beta_l}{\sqrt{1-\bar{\alpha}_l}}\Vec{\epsilon})$, where $\Vec{\epsilon}\sim\mathcal{N}(\Vec{0}, \Vec{I})$.
Therefore, although 
$\Vec{\mu}_{\theta}(\Vec{x}_l, l)$ can be directly modeled as the output of a neural network, it is also common to reparameterize 
$\Vec{\mu}_{\theta}(\Vec{x}_l, l)$ into the same form as the squared-error fitting target, namely
\begin{align}
\Vec{\mu}_{\theta}(\Vec{x}_l, l) = \frac{1}{\sqrt{\alpha_l}}
\left(
\Vec{x}_l - \frac{\beta_l}{\sqrt{1-\bar{\alpha}_l}}\Vec{\epsilon}_{\theta}(\Vec{x}_l, l)
\right),
\end{align}
and instead model 
$\Vec{\epsilon}_{\theta}(\Vec{x}_l, l)$ as the output of a neural network.
Under this parameterization, maximizing \refeq{elbo} with respect to $\Vec{\theta}$ becomes equivalent to minimizing 
\begin{align}
\mathcal{J}(\Vec{\theta}) = 
\sum_{l=1}^{L}
\mathbb{E}_{\Vec{x}_0, \Vec{\epsilon}}
[
c_l
\|
\Vec{\epsilon}_{\theta}(
\Vec{x}_l(\Vec{x}_0, \Vec{\epsilon}), l
)
-
\Vec{\epsilon}
\|_2^2
]
,
\label{eq:dpm_obj}
\end{align}
where $c_l$ is a constant independent of $\Vec{\theta}$, and
the expectation is taken over the training examples of $\Vec{x}_0$ and the random samples of $\Vec{\epsilon}\sim \mathcal{N}(\Vec{0},\Vec{I})$.
In practice, diffusion models are often formulated in this manner, where $\Vec{\epsilon}_{\theta}$ is trained to predict $\Vec{\epsilon}$ from $\Vec{x}_l(\Vec{x}_0, \Vec{\epsilon}) = \sqrt{\bar{\alpha}_l} \Vec{x}_0 + \sqrt{1-\bar{\alpha}_l} \Vec{\epsilon}$.

Once the parameter $\Vec{\theta}$ has been trained according to the above criterion, we obtain 
$p_{\Vec{\theta}}(\Vec{x}_{L-1} | \Vec{x}_L), 
\ldots, p_{\Vec{\theta}}(\Vec{x}_{0} | \Vec{x}_{1})$.
Consequently,  
a sample $\Vec{x}_0$ drawn from $p_{\Vec{\theta}}(\Vec{x}_0)$ can be obtained 
by sequentially sampling
$\Vec{x}_{L} \sim p_{\Vec{\theta}}(\Vec{x}_{L}), 
\Vec{x}_{L-1} \sim p_{\Vec{\theta}}(\Vec{x}_{L-1} | \Vec{x}_{L}), 
\ldots, 
\Vec{x}_{0} \sim p_{\Vec{\theta}}(\Vec{x}_{0} | \Vec{x}_{1})$.
By using $\Vec{\xi}\sim\mathcal{N}(\Vec{0},\Vec{I})$, 
sampling $\Vec{x}_{l-1} \sim p_{\Vec{\theta}}(\Vec{x}_{l-1} | \Vec{x}_{l})$
can be expressed explicitly as 
\begin{align}
\Vec{x}_{l-1} = 
\frac{1}{\sqrt{\alpha_l}}
\left(
\Vec{x}_l - \frac{\beta_l}{\sqrt{1-\bar{\alpha}_l}}\Vec{\epsilon}_{\theta}(\Vec{x}_l, l)
\right) 
+ \nu_l\Vec{\xi}.
\label{eq:reverse_diffusion_step}
\end{align}

\subsection{Relationship to score-based generative models}

To arrive at the idea underlying the proposed method described later, it is important to understand the relationship between diffusion models and score-based generative models, as well as the connection between the aforementioned sequential data sampling procedure and data sampling via Langevin dynamics.

Note that $\Vec{\epsilon}$ in \refeq{dpm_obj} denotes the Gaussian noise added to $\Vec{x}_0$ to obtain $\Vec{x}_l$.
Since $q(\Vec{x}_l|\Vec{x}_0)$ is Gaussian, 
$\nabla_{\Vec{x}_l} \log q(\Vec{x}_l|\Vec{x}_0)$ is given analytically as 
$- \frac{\Vec{x}_l - \sqrt{\bar{\alpha}_l} \Vec{x}_0}{1-\bar{\alpha}_l} =
-\frac{\Vec{\epsilon}}{\sqrt{1-\bar{\alpha}_l}}$. 
It follows that we can express $\Vec{\epsilon}$ in terms of $\nabla_{\Vec{x}_l} \log q(\Vec{x}_l|\Vec{x}_0)$ as 
\begin{align}
\Vec{\epsilon} = - \sqrt{1-\bar{\alpha}_l} \nabla_{\Vec{x}_l} \log q(\Vec{x}_l|\Vec{x}_0).
\end{align}
Substituting this expression into \refeq{dpm_obj} and performing simple algebraic manipulation, 
the $l$-th term of \refeq{dpm_obj} can be rewritten as
\begin{align}
\mathbb{E}_{\Vec{x}_0, 
\Vec{x}_l 
}
\left[
c_l(1-\bar{\alpha}_l)
\left\|
-
\frac{
\Vec{\epsilon}_{\theta}(
\Vec{x}_l,l
)}{
\sqrt{1-\bar{\alpha}_l}
}
-
\nabla_{\Vec{x}_l} \log q(\Vec{x}_l|\Vec{x}_0)
\right\|_2^2
\right]
.
\end{align}
This implies that  
$-\frac{
\Vec{\epsilon}_{\theta}(
\Vec{x}_l,l
)}{
\sqrt{1-\bar{\alpha}_l}
}$ is trained to approximate the conditional expectation of the conditional score,  
$\mathbb{E}_{\Vec{x}_0\sim q(\Vec{x}_0|\Vec{x}_l)}[\nabla_{\Vec{x}_l} \log q(\Vec{x}_l|\Vec{x}_0)]$, which is equal to the marginal score  $\nabla_{\Vec{x}_l} \log q(\Vec{x}_l)$.
Accordingly, by defining
\begin{align}
\Vec{s}_{\theta}(\Vec{x}_l,l) = 
-\frac{
\Vec{\epsilon}_{\theta}(
\Vec{x}_l,l
)}{
\sqrt{1-\bar{\alpha}_l}
},
\end{align}
$\Vec{s}_{\theta}(\Vec{x}_l,l)$
serves as an estimator of the score function of $\Vec{x}_l$.
For this reason, $\Vec{s}_{\theta}$ is commonly referred to as a score network.
With this definition, the reverse diffusion step given in \refeq{reverse_diffusion_step} can be interpreted as updating the current point $\Vec{x}_l$ in the direction of the gradient of $\log q(\Vec{x}_l)$ with step size $\beta_l$, followed by a scaling by $1/\sqrt{\alpha_l}$,  and the addition of a stochastic term $\nu_l\Vec{\xi}$.
Therefore, the reverse diffusion step can be viewed as a Langevin dynamics-based sampling step with an additional deterministic scaling by $1/\sqrt{\alpha_l}$.
Moreover, since $q(\Vec{x}_l)$ is given by $q(\Vec{x}_l)=\int q(\Vec{x}_l|\Vec{x}_0)p_{\rm data}(\Vec{x}_0)d\Vec{x}_0$, it follows that $q(\Vec{x}_l)$ is a distribution that is scheduled to smoothly interpolate between a standard normal distribution at $l=L$ and the target data distribution 
$p_{\rm data}(\Vec{x}_0)$ as $l$ approaches zero.
From this perspective, the reverse diffusion process amounts to an annealing-based procedure that searches for stationary points of $\log p_{\rm data}(\Vec{x}_0)$, starting from an initial point $\Vec{x}_L$.

\subsection{VoiceGrad}
\label{subsec:voicegrad}

VoiceGrad \cite{Kameoka2024_VoiceGrad} formulates VC within a diffusion-based 
generative framework by interpreting the source mel-spectrogram as a partially 
diffused instance of an underlying target mel-spectrogram at a specified 
diffusion timestep $L'$. To parameterize the reverse diffusion process, 
VoiceGrad employs either a score network $\Vec{s}_{\theta}$ or, equivalently 
up to a scaling factor, a noise-prediction network $\Vec{\epsilon}_{\theta}$, 
both jointly conditioned on a speaker embedding $\Vec{k}$, the diffusion 
timestep $l$, and a phonetic embedding sequence $\Vec{p}$. The network is 
trained on multi-speaker speech data to learn the score function over the 
mel-spectrogram space.

During inference, the learned network drives an iterative reverse diffusion 
process that gradually transforms the source mel-spectrogram into one that 
is consistent with the voice characteristics of a specified target speaker. 
Linguistic content is preserved throughout this process by conditioning the 
network on phonetic embeddings extracted from the source 
utterance.
In order to sufficiently attenuate source-specific characteristics, it is 
effective to initialize the reverse diffusion process with a noisy version 
of the source mel-spectrogram, obtained by injecting noise at an appropriate 
level, rather than using the source mel-spectrogram directly.

Zero-shot, any-to-any VC is enabled by conditioning the model on a speaker 
embedding $\Vec{k}$ generated by a pre-trained generalized end-to-end (GE2E) 
speaker encoder \cite{Wan2018}, allowing the system to generalize to previously 
unseen speakers using only a short reference utterance. Phonetic conditioning 
$\Vec{p}$ is provided via bottleneck features (BNFs) obtained from the 
phonetic representation model of Liu et al. \cite{Liu2021}, which is constructed 
by introducing an auxiliary bottleneck layer into an end-to-end phoneme 
recognition framework \cite{Kim2017}.

\subsection{LatentVoiceGrad}

VoiceGrad demonstrated strong performance in terms of timbre-related audio quality thanks to the reverse diffusion process performed in the mel-spectrogram domain.
Beyond voice timbre, speech signals also exhibit higher-level attributes such as intonation and accent, which vary in a complex manner depending on phonemic context, prosodic structure, and sentence position. While such attributes may appear as subtle, local differences in the mel-spectrogram domain, they often give rise to perceptually salient differences at a more abstract level. To enable these attributes to be transformed or generated with a level of priority comparable to that of voice timbre, it is therefore desirable to perform reverse diffusion in a representation space that is more abstract than the mel-spectrogram domain.
LatentVoiceGrad was proposed as one approach to address this limitation. 
Instead of operating directly on mel-spectrograms, LatentVoiceGrad performs reverse diffusion on the bottleneck feature sequence of a speaker-independent autoencoder that takes mel-spectrograms as both input and output, thereby retaining mel-spectrograms as the external input and output representations. 
This autoencoder is trained not only with a standard self-reconstruction loss but also with an adversarial loss that encourages the waveform synthesized by a neural vocoder from the decoder's mel-spectrogram output to be indistinguishable from a real speech waveform.

Let $\Vec{x}$ and $\Vec{x}_{\rm ref}$ denote the mel-spectrograms of input and reference speech, respectively, $\Vec{f}_{\phi}$ and $\Vec{g}_{\phi}$ the encoder and decoder of a speaker-independent mel-spectrogram autoencoder, respectively, $\Vec{z} = \Vec{f}_{\phi}(\Vec{x})$ the autoencoder bottleneck, and $\Vec{h}$ a mel-spectrogram vocoder.
As in VoiceGrad, it is also effective in LatentVoiceGrad to initialize the reverse diffusion process with an input mixed with Gaussian noise at an appropriate ratio $r$ (approximately 0.7).
Under these definitions, the VC procedure of LatentVoiceGrad is summarized in \refalgo{LatentVoiceGrad}.

\begin{algorithm}[t!]
\caption{LatentVoiceGrad's VC process}
\label{algo:LatentVoiceGrad}
\begin{algorithmic}
\REQUIRE $\{\beta_l, \alpha_l, \bar{\alpha}_l\}_{l=1}^{L}$, $\Vec{x}$, $\Vec{x}_{\rm ref}$, $L'$
\STATE $\Vec{k}\leftarrow \mathsf{SpeakerEncoder}(\Vec{x}_{\rm ref})$
\STATE $\Vec{p}\leftarrow \mathsf{PhoneticEncoder}(\Vec{x})$
\STATE Draw $\Vec{\epsilon} \sim\mathcal{N}(\Vec{0},\Vec{I})$
\STATE Initialize $\Vec{z} \leftarrow (1-r)\Vec{f}_{\phi}(\Vec{x}) + r \Vec{\epsilon}$
\FOR{$l=L'$ to $1$}
\STATE Draw $\Vec{\xi} \sim\mathcal{N}(\Vec{0},\Vec{I})$
\STATE Update 
$\Vec{z}
\leftarrow
\frac{1}{\sqrt{\alpha_l}}
\left(
\Vec{z} +
\beta_l
\Vec{s}_{\theta}(\Vec{z}, l, \Vec{k}, \Vec{p})
\right) + \nu_l \Vec{\xi}$
\ENDFOR
\STATE $\Vec{y}\leftarrow \Vec{h}(\Vec{g}_{\phi}(\Vec{z}))$
\RETURN $\Vec{y}$
\end{algorithmic}
\end{algorithm}

\section{Proposed: AccentGrad}
\label{sec:proposed}

\begin{figure*}[t!]
\centering
\begin{minipage}[t!]{.94\linewidth}
\includegraphics[width=\columnwidth]{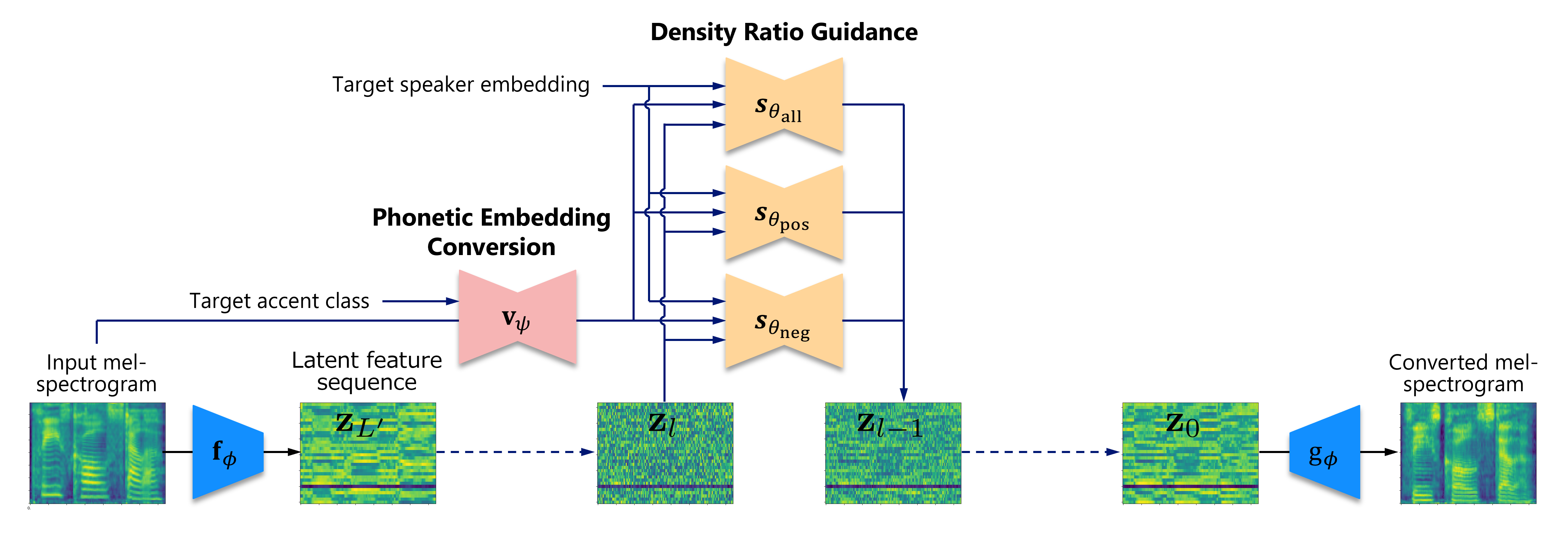}
\centering
\caption{Overall architecture of AccentGrad.}
\label{fig:overall}
\end{minipage}
\end{figure*}

\subsection{Problem Formulation and Motivation}
\label{subsec:motivation}

Our objective is to achieve reference-free AC using non-parallel
multi-accent speech data. Specifically, given an input utterance
and a specified target accent, we aim to modify the accent of the
input speech while preserving its linguistic content and speaker
identity, without requiring a target-accent reference utterance at
inference time or paired source--target accent utterances during
training.

As discussed in \refsec{preliminaries}, diffusion models learn the score
function of a data distribution, and their reverse diffusion process
can be steered by appropriately manipulating this score function.
This property provides a natural mechanism for controlling accent
at the level of the learned speech distribution.
We therefore use LatentVoiceGrad as
the basis for investigating distribution-level accent control.

Two technical challenges arise when adapting this framework to
reference-free AC. First, the original LatentVoiceGrad does not
provide an explicit mechanism for steering the reverse diffusion
process toward a specified accent distribution. Second, the phonetic
embedding sequence used to condition the score network may itself
retain source-accent information, potentially causing the source
accent to persist in the converted speech. To address these two
challenges, we introduce DRG for
distribution-level accent control and PEC for representation-level accent control, respectively.
The overall architecture of AccentGrad is illustrated in \reffig{overall}.

\subsection{Density Ratio Guidance}
\label{subsec:drg}

As discussed in the previous subsection, a key requirement for
distribution-level accent control is to steer the reverse diffusion
process toward a specified target-accent distribution.
A straightforward approach would be to train a single score network
conditioned on an accent label and apply classifier-free guidance
(CFG) during inference.
Such an approach represents multiple accent distributions within a
single conditional model and controls the generated accent by
amplifying the difference between the accent-conditioned and
unconditional scores.
While this provides a simple and general mechanism for conditional
generation, accent-related characteristics are often
phonetic-context dependent and locally manifested in speech.
It may therefore be difficult for a single score network to
sufficiently separate such fine-grained accent-specific
characteristics solely through accent conditioning.
This motivates us to consider an alternative approach that explicitly
models the contrast between target- and non-target-accent
distributions.

Specifically, the multi-speaker training corpus is partitioned
according to whether each utterance is associated with the target
accent or a non-target accent. For the formulation below, we refer
to these two subsets as the positive and negative subsets,
respectively. 
Three score networks are then trained using this partitioning: one
on the full dataset, one exclusively on the positive samples, and one
exclusively on the negative samples.
During inference, these pretrained networks are jointly utilized to
guide the reverse diffusion process, encouraging the generated
representation to exhibit characteristics typical of the positive
samples while suppressing those associated with the negative samples.
We refer to this approach as DRG.

Let $\Vec{z}$ denote either the mel-spectrogram of a training speech sample or the corresponding autoencoder bottleneck. Each training sample is assumed to be labeled in advance as either a positive or a negative example. 
Let $p_{\rm pos}$, $p_{\rm neg}$, and $p_{\rm all}$ denote the data distributions of the positive samples, the negative samples, and all samples, respectively. 
In AC, speech utterances from speakers with the target accent are treated as positive samples, while those with other accents are treated as negative samples.
If the goal is to generate representations $\Vec{z}$ that exhibit characteristics typical of the positive samples while avoiding characteristics associated with the negative samples, one possible choice is to define the target data distribution as
\begin{align}
p_{\rm target}(\Vec{z}) \propto p_{\rm all}(\Vec{z}) \frac{p_{\rm pos}(\Vec{z})}{p_{\rm neg}(\Vec{z})},
\label{eq:p_target}
\end{align}
that is, a distribution obtained by reweighting $p_{\rm all}$ according to the density ratio between the positive and negative distributions.
Since $p_{\rm pos}$, $p_{\rm neg}$, and $p_{\rm all}$ contribute multiplicatively to the target distribution,
the score function of 
$p_{\rm target}(\Vec{z})$ can be written as a sum and difference of the score functions of 
$p_{\rm all}$, $p_{\rm pos}$, and $p_{\rm neg}$ as
$\nabla_{\Vec{z}}\log p_{\rm target}(\Vec{z}) = \nabla_{\Vec{z}}\log p_{\rm all}(\Vec{z}) + \nabla_{\Vec{z}}\log p_{\rm pos}(\Vec{z}) - \nabla_{\Vec{z}}\log p_{\rm neg}(\Vec{z})$.
Accordingly, if score networks 
$\Vec{s}_{\Vec{\theta}_{\rm pos}}$, $\Vec{s}_{\Vec{\theta}_{\rm neg}}$, and $\Vec{s}_{\Vec{\theta}_{\rm all}}$
are trained using only the positive samples, only the negative samples, and the full set of samples, respectively, one can define a guided score as
\begin{align}
\Vec{s}_{\rm guided} = \Vec{s}_{\Vec{\theta}_{\rm all}} + \Vec{s}_{\Vec{\theta}_{\rm pos}} - \Vec{s}_{\Vec{\theta}_{\rm neg}}.
\end{align}
By performing reverse diffusion using this guided score, the reverse diffusion process can be steered toward searching for stationary points of $\log p_{\rm target}(\Vec{z})$.

To allow flexible control over the strength of the density-ratio-based guidance described above, one may alternatively define the target data distribution as
\begin{align}
p_{\rm target}(\Vec{z}) \propto p_{\rm all}(\Vec{z})^{\eta} \frac{p_{\rm pos}(\Vec{z})^{1-\eta+\gamma}}{p_{\rm neg}(\Vec{z})^{\gamma}},
\end{align}
where $\eta$ and $\gamma$ are hyperparameters that control the relative contributions of $p_{\rm all}$, $p_{\rm pos}$, and $p_{\rm neg}$.
Under this formulation, the corresponding guided score function is given by
\begin{align}
\Vec{s}_{\rm guided} = \eta \Vec{s}_{\Vec{\theta}_{\rm all}} + (1-\eta+\gamma)\Vec{s}_{\Vec{\theta}_{\rm pos}} - \gamma \Vec{s}_{\Vec{\theta}_{\rm neg}}.
\end{align}
For example, when $(\eta,\gamma)=(1,0)$, the target distribution
reduces to $p_{\rm target}=p_{\rm all}$ and the guided score reduces
to $\Vec{s}_{\Vec{\theta}_{\rm all}}$, 
recovering the score function used in the original LatentVoiceGrad.
When $(\eta, \gamma) = (1, 1)$, the formulation reduces to the definition 
of $p_{\rm target}$ given in \refeq{p_target}.

This strategy is motivated by two key considerations.
First, 
unlike guidance based solely on accent conditioning within a
single score network, DRG explicitly contrasts the distributions of
target- and non-target-accent speech through separately trained score
networks.
This explicit separation may be advantageous when accent-related
characteristics are difficult to disentangle solely through
conditioning within a single model. Such characteristics can include
differences in phonetic realization, such as vowel quality and
consonant realization, as well as prosodic characteristics such as
stress, rhythm, and intonation, and their acoustic manifestations can
depend on phonetic context and vary over time.
DRG does not explicitly model these linguistic phenomena individually;
rather, it is designed to shift the generated speech toward their
acoustic manifestations represented in the target-accent training
distribution.
By incorporating both positive and negative scores, DRG directly
promotes characteristics associated with the target accent while
suppressing those associated with non-target accents.
Second, DRG retains the score network trained on the full dataset.
In practice, positive samples, i.e., speech utterances from speakers
with a specific target accent, often represent only a small portion
of the overall corpus.
Since preserving the input speaker's voice characteristics benefits
from exposure to speech from a broad range of speakers, the score
network trained on the full dataset is expected to contribute to
speaker preservation while the positive and negative score networks
provide accent-specific guidance.

\begin{figure*}[t!]
\centering
\begin{minipage}[t!]{.7\linewidth}
\includegraphics[width=\columnwidth, trim=2 0 0 0,  clip]{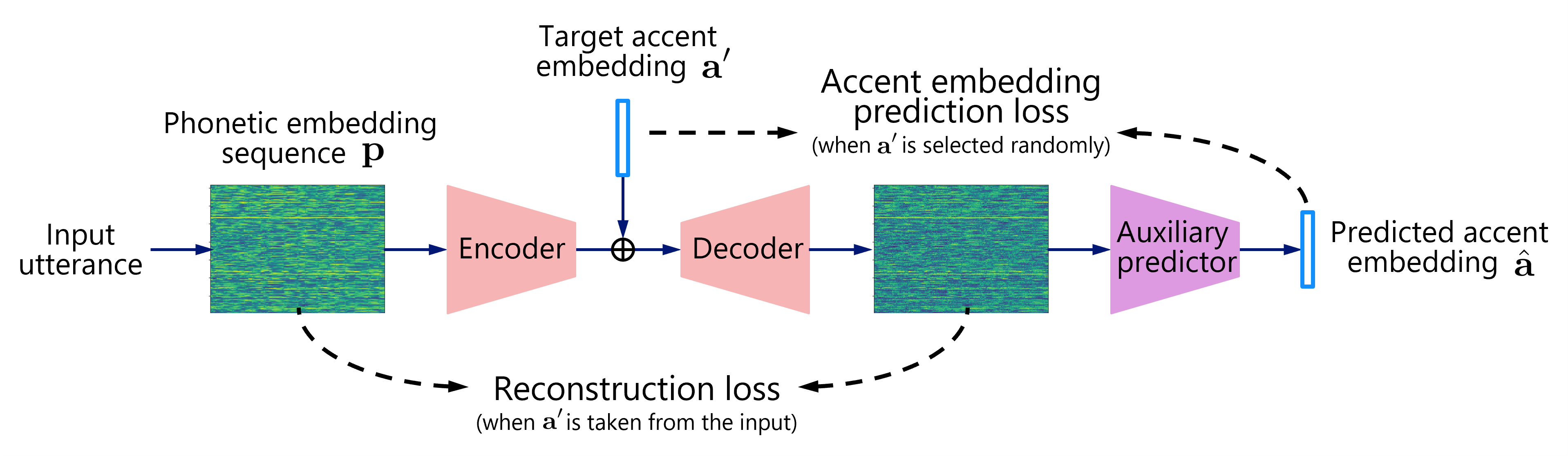}
\centering
\caption{Training framework of ACVAE for phonetic embedding conversion.}
\label{fig:ppgvae}
\end{minipage}
\end{figure*}

\subsection{Phonetic Embedding Conversion}

In both VoiceGrad and LatentVoiceGrad, the score network is
conditioned on a phonetic embedding sequence $\Vec{p}$ in order to
preserve linguistic content during conversion.
When $\Vec{p}$ is represented by continuous speech-derived features
rather than purely symbolic phoneme labels, however, it may encode
not only phonetic content but also pronunciation-related
characteristics of the input speech.
In particular, since this study employs BNFs as phonetic embeddings,
and prior BNF-based AC studies have shown that transforming BNFs is
effective for accent modification, the input BNF sequence can be
expected to retain residual source-accent information.
Directly conditioning the score network on such a representation may
therefore cause the source accent to persist in the converted speech.

To mitigate this effect, we introduce phonetic embedding conversion
(PEC), which transforms the phonetic embedding sequence $\Vec{p}$ into
a representation that more strongly reflects the target accent before
it is used to condition the score network.
Using a target-accent embedding $\Vec{a}'$ as an auxiliary conditioning
input, the transformation is expressed as
\begin{align}
\hat{\Vec{p}} = \Vec{v}_{\psi}(\Vec{p}, \Vec{a}'),
\end{align}
where $\psi$ denotes the parameters of the phonetic embedding
converter $\Vec{v}_{\psi}$.
The target-accent embedding used to condition the converter may be
defined either as a speaker embedding of a speaker exhibiting the
target accent or as an embedding corresponding to a target-accent
label.
In this study, we use the latter formulation and represent the accent
using a binary label that distinguishes the target accent from
non-target accents.

Under this formulation, the phonetic embedding converter
$\Vec{v}_{\psi}$ can be trained using non-parallel data with
conditional generative modeling frameworks such as a conditional
variational autoencoder (CVAE), a conditional generative adversarial
network (CGAN), or their variants.
In the following, we describe the modeling and training procedure of
$\Vec{v}_{\psi}$ using a CVAE-based formulation.

There are various ways to train $\Vec{v}_{\psi}$ using non-parallel data. 
One representative approach is to model 
$\Vec{v}_{\psi}$ as a CVAE consisting of an encoder and a decoder. 
Specifically, let $\Vec{a}$ denote an accent embedding, and 
$\Vec{p}$ denote a phonetic embedding sequence. The encoder 
distribution $q_{\psi}(\Vec{c}|\Vec{p})$ first samples a latent variable 
sequence $\Vec{c}$ from the input $\Vec{p}$. Subsequently, using the 
sampled $\Vec{c}$ together with $\Vec{a}$, the decoder distribution 
$p_{\psi}(\Vec{p}|\Vec{c}, \Vec{a})$ aims to reconstruct $\Vec{p}$. 
The parameters $\psi$ of the encoder and decoder are optimized so that 
samples drawn from the decoder faithfully reconstruct the original phonetic 
embedding sequence.
Once $\Vec{\psi}$ has been learned in this manner, let $\Vec{p}$ be the 
phonetic embedding sequence extracted from the source speech, 
and $\Vec{a}'$ the target-accent embedding. The following sampling process,
\begin{align}
\hat{\Vec{c}} &\sim q_{\psi}(\Vec{c} | \Vec{p}),
\label{eq:ppg-vae_encoding}
\\
\hat{\Vec{p}} &\sim p_{\psi}(\Vec{p} | \hat{\Vec{c}}, \Vec{a}'),
\label{eq:ppg-vae_decoding}
\end{align}
can then be regarded as the phonetic embedding converter $\Vec{v}_{\psi}$, 
yielding the converted phonetic embedding sequence $\hat{\Vec{p}}$.

However, standard CVAE training primarily emphasizes reconstruction
of $\Vec{p}$, and the decoder may therefore rely only weakly on the
conditioning accent variable $\Vec{a}$.
In such a case, the inference procedure above may reproduce a
representation close to the input $\Vec{p}$ even when a different
target-accent embedding $\Vec{a}'$ is provided, resulting in
insufficient accent conversion.
To encourage the generated phonetic embedding to more strongly reflect
the conditioning accent, we adopt the Auxiliary Classifier Variational
Autoencoder (ACVAE) training framework
\cite{Kameoka2019IEEETrans_ACVAE-VC}, 
as illustrated in Fig.~\ref{fig:ppgvae}.

In ACVAE training, an auxiliary predictor $r_{\rho}(\Vec{a}|\Vec{p})$ is 
additionally introduced to predict the accent embedding (or accent label) 
$\Vec{a}$ from a phonetic embedding sequence $\Vec{p}$. 
The parameters $\rho$ of this auxiliary predictor are jointly optimized 
together with the parameters $\psi$ of the encoder distribution 
$q_{\psi}(\Vec{c}|\Vec{p})$ and the decoder distribution 
$p_{\psi}(\Vec{p}|\Vec{c}, \Vec{a})$.
Specifically, in addition to the CVAE training objective, the following 
criteria are incorporated into the overall training objective to optimize 
$\psi$ and $\rho$:
\begin{align}
\mathcal{L}(\psi,\rho) =&
\mathbb{E}_{(\Vec{p}, \Vec{a})
\sim p_{\rm data}(\Vec{p}, \Vec{a}), 
\Vec{c}\sim q_{\psi}(\Vec{c}|\Vec{p})}
\nonumber\\
&
\mathbb{E}_{\Vec{a}'
\sim p_{\rm data}(\Vec{a}), 
\Vec{p}\sim p_{\psi}(\Vec{p}|\Vec{c}, \Vec{a}')}
[\log r_{\rho}(\Vec{a}'|\Vec{p}) ]
,
\label{eq:acvae_obj1}
\end{align}
and
\begin{align}
\mathcal{I}(\rho) =
\mathbb{E}_{(\Vec{p}, \Vec{a}) 
\sim p_{\rm data}(\Vec{p}, \Vec{a})
}
[
\log r_{\rho}(\Vec{a}|\Vec{p})
].
\label{eq:acvae_obj2}
\end{align}
\refeq{acvae_obj1} represents a criterion computed according to the 
following procedure.
First, (1) given a randomly selected training sample pair $(\Vec{p}, \Vec{a})$, 
a latent variable $\Vec{c}$ is sampled from the encoder distribution 
$q_{\psi}(\Vec{c}|\Vec{p})$.
Next, (2) a randomly selected accent embedding $\Vec{a}'$ is provided, 
for example, by shuffling 
the accent embeddings across sample pairs within a minibatch, and a 
phonetic embedding sequence $\Vec{p}$ is sampled from the decoder 
distribution $p_{\psi}(\Vec{p}|\Vec{c}, \Vec{a}')$.
Finally, (3) the sampled $\Vec{p}$ is fed into the auxiliary predictor 
$r_{\rho}(\Vec{a}|\Vec{p})$, and the objective encourages the predictor 
to assign a high probability to the conditioning accent $\Vec{a}'$.
Steps (1) and (2) correspond to the inference (sampling) process described 
in \refeqs{ppg-vae_encoding}{ppg-vae_decoding}. 
Accordingly, \refeq{acvae_obj1} encourages the phonetic embedding
generated through the inference path to be consistent with the
conditioning accent $\Vec{a}'$.
On the other hand, \refeq{acvae_obj2} trains the auxiliary predictor
to correctly infer the ground-truth accent label $\Vec{a}$ from an
observed phonetic embedding sequence.

When $\Vec{a}$ is a continuous embedding vector, the auxiliary predictor 
$r_{\rho}(\Vec{a}|\Vec{p})$ can, for example, be modeled as a Gaussian distribution whose mean is given by 
$\Vec{\mu}_{\rho}(\Vec{p})$, where $\Vec{\mu}_{\rho}(\cdot)$ is parameterized by a neural network. 
In this case, maximizing $\log r_{\rho}(\Vec{a}|\Vec{p})$ corresponds to minimizing a squared error term between 
$\Vec{a}$ and $\Vec{\mu}_{\rho}(\Vec{p})$ (up to an additive constant), assuming a fixed or identity covariance.
On the other hand, when $\Vec{a}$ is a binary variable indicating whether or not $\Vec{p}$ exhibits the target accent, 
$r_{\rho}(\Vec{a}|\Vec{p})$ can be modeled as a Bernoulli distribution whose success probability is given by 
$\sigma(\mu_{\rho}(\Vec{p}))$, where $\sigma(\cdot)$ denotes the sigmoid function. In this case, 
$- \log r_{\rho}(\Vec{a}|\Vec{p})$ reduces to the standard binary cross-entropy loss.
In this study, we choose to treat $\Vec{a}$ as a binary variable and adopt the latter formulation.

Let $\Vec{x}$ denote the mel-spectrogram of the input speech, and let
$\Vec{x}_{\rm ref}$ denote a reference speech sample providing the
speaker characteristics to be preserved in the converted speech.
Let $\Vec{a}'$ denote the target-accent embedding, represented in this
study as a binary target-accent label, and let $\Vec{v}_{\psi}$ denote
the phonetic embedding converter.
Under these definitions, the AC process using AccentGrad with the
three score networks
$\Vec{s}_{\theta_{\rm all}}$,
$\Vec{s}_{\theta_{\rm pos}}$, and
$\Vec{s}_{\theta_{\rm neg}}$
is summarized in \refalgo{AccentGrad}.

\subsection{Sequential Training of the Modular Pipeline}
\label{subsec:sequential_training}

{
AccentGrad consists of multiple modules, including the autoencoder,
the phonetic embedding converter, and the diffusion model.
These modules are trained sequentially.
}
A potential issue with such a modular architecture is that estimation
errors or representation distortions introduced by an upstream module
may propagate to subsequent modules.
In particular, if each downstream module is trained only on ideal
or independently extracted intermediate representations, a mismatch
can arise between the representations observed during training and
those actually received at inference time.

{
To mitigate this train--test mismatch, we incorporate intermediate
representations produced by the preceding pretrained and fixed
modules into the training of each downstream module.
}
Consequently, the downstream
modules are exposed during training to the estimation errors and
representation distortions introduced by the upstream modules and
learn to operate on intermediate representations that more closely
reflect those encountered at inference time.
Specifically, the three score networks used for DRG are trained using
the latent representations actually produced by the pretrained and
fixed autoencoder.
For the phonetic conditioning, we use both the original phonetic
embeddings and the converted phonetic embeddings produced by the
pretrained and fixed phonetic embedding converter.
For each training utterance, the conditioning representation is
constructed as
\begin{align}
    \Vec{p}_{\mathrm{mix}}
    =
    \omega \Vec{p}_{\mathrm{org}}
    +
    (1-\omega)\Vec{p}_{\mathrm{conv}},
\end{align}
where $\Vec{p}_{\mathrm{org}}$ and $\Vec{p}_{\mathrm{conv}}$ denote
the original and converted phonetic embeddings, respectively, and
a single mixing coefficient $\omega \sim \mathcal{U}(0,1)$ is randomly sampled for each
training utterance.
Thus, the score networks are exposed during training to a continuum
of intermediate representations ranging from the original phonetic
embeddings to the actual outputs of the phonetic embedding converter.
This mixing procedure exposes the score networks to variations
between the original and converted phonetic representations and
is intended to improve their robustness to representation changes
introduced by the preceding phonetic embedding converter.
The effectiveness of this sequential training procedure is
experimentally examined in \refsubsec{ablation}.

\begin{algorithm}[t!]
\caption{AccentGrad's AC process}
\label{algo:AccentGrad}
\begin{algorithmic}
\REQUIRE $\{\beta_l, \alpha_l, \bar{\alpha}_l\}_{l=1}^{L}$, $\Vec{x}$, $\Vec{x}_{\rm ref}$, $\Vec{a}'$, $L'$, $(\eta,\gamma)$
\STATE $\Vec{k}\leftarrow \mathsf{SpeakerEncoder}(\Vec{x}_{\rm ref})$
\STATE $\Vec{p}\leftarrow \mathsf{PhoneticEncoder}(\Vec{x})$
\STATE Convert $\Vec{p}\leftarrow \Vec{v}_{\psi}(\Vec{p}, \Vec{a}')$
\STATE Draw $\Vec{\epsilon} \sim\mathcal{N}(\Vec{0},\Vec{I})$
\STATE Initialize $\Vec{z} \leftarrow (1-r)\Vec{f}_{\phi}(\Vec{x}) + r \Vec{\epsilon}$
\FOR{$l=L'$ to $1$}
\STATE Update $\Vec{s}_{\rm guided} \leftarrow 
\eta
\Vec{s}_{\theta_{\rm all}}
+
(1-\eta+\gamma)
\Vec{s}_{\theta_{\rm pos}}
-
\gamma
\Vec{s}_{\theta_{\rm neg}}
$
\STATE Draw $\Vec{\xi} \sim\mathcal{N}(\Vec{0},\Vec{I})$
\STATE Update 
$\Vec{z}
\leftarrow
\frac{1}{\sqrt{\alpha_l}}
\left(
\Vec{z} +
\beta_l
\Vec{s}_{\rm guided}
\right) + \nu_l \Vec{\xi}$
\ENDFOR
\STATE $\Vec{y}\leftarrow \Vec{h}(\Vec{g}_{\phi}(\Vec{z}))$
\RETURN $\Vec{y}$
\end{algorithmic}
\end{algorithm}

\section{Experiments}
\label{sec:experiments}

\subsection{Experimental Conditions}

We conducted English accent conversion experiments to evaluate the
effectiveness of the proposed AccentGrad method under multiple
source--target accent conditions. Our main experiment considered
conversion from non-American accents to an American accent, while
additional experiments examined conversion from an American accent
to other target accents.

For training, we used speech data drawn from the CMU ARCTIC Speech
Database \cite{Kominek2004}, L2-ARCTIC \cite{Zhao2018}, and the CSTR
VCTK Corpus (version 0.92)\footnote{\url{https://datashare.ed.ac.uk/handle/10283/3443}},
comprising a total of 142 speakers and 74,187 utterances.
For the main non-American-to-American conversion experiment,
the positive (target-accent) data consisted of speech from
30 American speakers drawn from CMU ARCTIC and VCTK 0.92,
including eight speakers from CMU ARCTIC and 22 speakers
from VCTK 0.92. The remaining non-American speakers were
used as negative training data.
This partition was used to train the
positive, negative, and full score networks required for DRG, as well
as the phonetic embedding converter.

For the main non-American-to-American conversion experiment,
we used 13 non-American source speakers covering seven
linguistic/accent backgrounds, including both L1 and L2
English varieties. 
Each speaker contributed 132 test utterances,
resulting in a total of 1,716 input utterances.
The source speakers and their linguistic
backgrounds are summarized in Table~\ref{tab:source_speakers}.
Note that the evaluation speakers were not held out at the speaker level, 
whereas the evaluation utterances were held out from training; thus, there 
was no utterance-level overlap between the training and evaluation data. 
{
The primary objective of these experiments was to evaluate
the ability of AccentGrad to modify accent characteristics
while preserving source-speaker identity on unseen utterances.
Importantly, although the evaluation speakers were represented
in the training data, no target-accent speech from these
source speakers was available for training.
Given the limited number of available speakers for some
accent groups, we adopted this protocol to retain sufficient
speaker and accent diversity in both the training and
evaluation sets.
The present experiments therefore do not establish
the generalization capability of AccentGrad to speakers
unseen during training.
}

To further examine whether the proposed method can perform accent
conversion beyond the non-American-to-American direction, we also
conducted American-to-Indian and American-to-Scottish conversion
experiments. 
For the American-to-Indian experiment, the positive
(target-accent) data consisted of speech from 12 Indian speakers
drawn from CMU ARCTIC, L2-ARCTIC, and VCTK 0.92
(5, 4, and 3 speakers, respectively).
For the American-to-Scottish experiment, the positive
(target-accent) data consisted of speech from 20 Scottish speakers
drawn from CMU ARCTIC and VCTK 0.92 (1 and 19 speakers,
respectively).
{
These experiments extend the evaluation of AccentGrad to
conversion toward accents other than American English.
}

In addition to converted speech, natural speech from the corresponding
accent groups was evaluated as a reference for interpreting the
accent-related objective metrics. This is particularly important
because the absolute outputs of accent classifiers can depend on their
label inventories and decision boundaries. Details of the evaluation
metrics are provided in the following subsection.

\begin{table}[t]
\caption{Source speakers used for the main non-American-to-American
accent conversion evaluation.}
\label{tab:source_speakers}
\centering
\begin{adjustbox}{max width=\columnwidth}
\begin{tabular}{lll}
\toprule
Dataset & Linguistic background & Speakers \\
\midrule
CMU ARCTIC & Scottish English
    & \texttt{awb} \\
CMU ARCTIC & Indian English
    & \texttt{ksp} \\
L2-ARCTIC & Arabic (L1)
    & \texttt{aba}, \texttt{ybaa}, \texttt{zhaa} \\
L2-ARCTIC & Chinese (L1)
    & \texttt{bwc}, \texttt{ncc}, \texttt{txhc} \\
L2-ARCTIC & Hindi (L1)
    & \texttt{rrbi}, \texttt{tni} \\
L2-ARCTIC & Spanish (L1)
    & \texttt{erms}, \texttt{njs} \\
L2-ARCTIC & Vietnamese (L1)
    & \texttt{pnv} \\
\midrule
\multicolumn{2}{l}{Total} & 13 speakers \\
\bottomrule
\end{tabular}
\end{adjustbox}
\end{table}

As acoustic features, we used 80-dimensional log mel-spectrograms.
A speaker-independent (universal) HiFi-GAN
vocoder\footnote{\url{https://github.com/jik876/hifi-gan}}
\cite{Kong2020}, pretrained on {22.05~kHz} speech, was employed to
synthesize waveforms from the generated mel-spectrograms.
Since the speech corpora used to train and evaluate AccentGrad
contain signals sampled at both {16~kHz} and {22.05~kHz}, all audio
signals were resampled to {22.05~kHz} to match the sampling rate of
the pretrained vocoder.
Note that this upsampling does not introduce additional
high-frequency information into the original {16~kHz} recordings.

\subsection{Evaluation Metrics}

We evaluated the converted speech from five complementary perspectives: 
accent conversion, speaker preservation, linguistic content preservation, 
speech quality, and prosodic preservation.

To evaluate accent conversion, we employed two independently developed
accent recognition models with different underlying architectures:
CommonAccent\footnote{\url{https://github.com/JuanPZuluaga/accent-recog-slt2022}}
\cite{Zuluaga-Gomez2023} and GenAID~\cite{zhong2025accentbox}.
For each model, we report the percentage of converted utterances
classified into the intended target-accent class, referred to as the
target-class rate. 
{
Using two different accent recognition models allows us to
assess the consistency of the observed accent-conversion
trends across classifiers.
}
In addition, using GenAID, we compute Accent Embedding Cosine
Similarity (AECS) as a continuous measure of similarity to the target
accent. Specifically, for American-accent conversion, we first extract
GenAID accent embeddings from natural speech of three American English
speakers (\texttt{bdl}, \texttt{clb}, and \texttt{slt}) and construct a target-accent reference
embedding by averaging these embeddings over all utterances and
normalizing the resulting mean vector. AECS is then computed as the
cosine similarity between the GenAID accent embedding of each converted
utterance and this target-accent reference embedding. Thus, the
target-class rates provide discrete classifier-based measures of
accent conversion, whereas AECS provides a continuous embedding-based
measure of proximity to the target accent.

Since absolute target-class rates can depend on the label inventory
and decision boundaries of each accent classifier, we additionally
evaluate natural speech from the corresponding accent groups as
reference values. 
{
These natural-speech results provide empirical reference points
for interpreting the target-class rates and AECS values obtained
for converted speech.
Note that they do not necessarily constitute upper or lower bounds.
}

Speaker preservation was evaluated using cosine similarity between
speaker embeddings extracted from the source and converted utterances.
We employed two speaker embedding models: the Resemblyzer speaker
encoder\footnote{\url{https://github.com/resemble-ai/Resemblyzer}}
\cite{Wan2018} and a WavLM-based
speaker representation model~\cite{Chen2022}. We refer to the resulting
metrics as SECS and WavLM-SECS, respectively. 
{
Since neither speaker representation is guaranteed to be invariant
to accent-related variation, these metrics provide complementary
measures of speaker-identity preservation that may also reflect
accent differences.
}

Linguistic content preservation was assessed in terms of character
error rate (CER), computed using a wav2vec 2.0-based ASR model
\cite{Baevski2020}. Speech quality was evaluated using the predicted
mean opinion score (pMOS) estimated by UTMOS \cite{Saeki2022}.

Finally, we evaluated prosodic characteristics from two complementary
perspectives: preservation of the source prosody and similarity to
the target-accent prosody. For source-prosody preservation, we first
measured the duration ratio between the converted and source
utterances. Since AccentGrad preserves the phonetic timing of the
source utterance, the source and converted speech were compared
frame by frame without temporal alignment. On frames that were voiced
in both utterances, we computed the correlation between their
log-$F_0$ contours and the root mean squared error (RMSE) of their
$F_0$ values expressed in semitones.
To additionally examine whether accent conversion shifts the prosody
toward that of the target accent, we compared both the source and
converted utterances with natural target-accent reference utterances.
Because the timing can differ across speakers, each pair of utterances
was temporally aligned by dynamic time warping (DTW) based on their
mel-cepstral coefficient sequences. The correlation between the
log-$F_0$ contours was then computed over frames that were voiced in
both DTW-aligned sequences. For multiple target-accent reference
speakers, the correlations were averaged across the reference
speakers. We report the source-to-target and converted-to-target
log-$F_0$ correlations, together with their difference, defined as
the converted-to-target correlation minus the source-to-target
correlation. A positive difference therefore indicates that the
converted $F_0$ contour became more similar to those of the
target-accent reference utterances.

\subsection{Model Setup and Baseline Methods}
\label{subsec:model_setup}

The score network
$\Vec{s}_{\theta}$ was implemented using the same architecture as the
VoiceGrad score network \cite{Kameoka2024_VoiceGrad}. Specifically, it
adopts a fully convolutional U-Net structure composed of
one-dimensional strided and transposed convolutional layers with gated
linear units.
Whereas the original VoiceGrad score network uses 80 input and output
channels, the present score network employs 32 input and output
channels.
The number of diffusion timesteps $L$ was set to 20.
The noise variance schedules $\{\sigma_l\}_{1\le l\le L}$ and
$\{\beta_l\}_{1\le l \le L}$ were configured following the settings
described in \cite{Kameoka2024_VoiceGrad}.

The score networks were trained from random initialization using the Adam
optimizer \cite{Kingma2015short}, with a learning rate of 0.0002 and a
mini-batch size of 8.
As described in Section~IV-D, the modules of AccentGrad were trained
sequentially. Once an upstream module was trained, its parameters were
fixed, and its actual inference outputs were used to train the
subsequent module. In particular, the score networks were trained
using the latent representations produced by the pretrained
autoencoder and the converted phonetic embeddings produced by the
pretrained phonetic embedding converter.

We compared the proposed method with both parallel and non-parallel
baseline approaches. As parallel S2S-based baselines, we included a
cascade approach that combines an S2S model with a frame-based VC
model \cite{Huang2023}, hereafter referred to as Cascade, as well as
the Synthetic Target Generation (STG) method \cite{Zhao2021}, which
constructs pseudo-parallel training data using a frame-based VC
system. As a representative non-parallel baseline, we included Vevo
\cite{Zhang2025}, a VQ-VAE-based approach that disentangles content
and style components by adjusting the vocabulary size of the VQ
codebook.
Vevo is particularly relevant to the present study because it enables
accent conversion using non-parallel training data through
disentanglement of linguistic content and other speech attributes.

We additionally included Seed-VC \cite{Liu2024SeedVC}, a modern
reference-based zero-shot VC method. Unlike AccentGrad, Seed-VC is not
designed specifically for reference-free accent conversion and aims
to reproduce the voice characteristics of a target speaker from a
reference utterance. Consequently, its conversion objective differs
from that of AccentGrad, which aims to preserve the source-speaker
identity while modifying the accent toward a specified target accent.
Nevertheless, Seed-VC provides a useful and strong baseline for examining
the extent to which a modern zero-shot VC system can implicitly
transfer accent characteristics from target-speaker reference speech.

To run these methods, we used the official source codes provided by
the respective authors\footnote{
STG: \url{https://github.com/unilight/seq2seq-vc/tree/main/egs/l2-arctic}\\
Cascade: \url{https://github.com/unilight/seq2seq-vc/tree/main/egs/l2-arctic}\\
Vevo: \url{https://github.com/open-mmlab/Amphion/tree/main/models/vc/vevo}\\
Seed-VC: \url{https://github.com/Plachtaa/seed-vc}
}.

{
Cascade and STG were selected as representative
non-diffusion-based AC methods with well-documented,
publicly available implementations and experimental
recipes, allowing us to conduct reproducible comparisons.
Vevo and Seed-VC were included to assess the performance
of AccentGrad against more recent, high-performing
speech conversion systems.
}

\subsection{Ablation Studies}
\label{subsec:ablation}

We first conducted a series of ablation studies to examine the
contributions of the main design components of AccentGrad.
Specifically, we investigated (1) the individual and combined effects
of density-ratio guidance (DRG) and phonetic embedding conversion
(PEC), including the effect of the DRG hyperparameters $\eta$ and
$\gamma$, (2) the effectiveness of the sequential training strategy
described in \refsubsec{sequential_training}, and (3) the effect of 
performing diffusion modeling in the latent space rather than directly in the
mel-spectrogram space.

\smallskip
\noindent{\bf Effects of DRG and PEC:}~
We first examined the individual and combined contributions of DRG
and PEC to the main non-American-to-American conversion task.
Table~\ref{tab:ablation_drg_pec} summarizes the objective evaluation results
over all 1,716 test utterances. For DRG, we evaluated several settings
of $(\eta,\gamma)$, including $(1,0)$, which corresponds to using only
the full-data score network, $(0,0)$, which corresponds to using only
the positive score network, and settings with a nonzero negative-score
contribution. Each setting was evaluated both with and without PEC.
Note that the condition with PEC disabled and the score-combination rule
$\Vec{s}_{\rm all}$ corresponds to the original LatentVoiceGrad
and thus serves as the baseline for evaluating the contributions
of DRG and PEC.

The positive score alone substantially increased the target-class
rates compared with the full-data score, confirming that the
target-accent distribution provides a strong steering signal.
Importantly, incorporating the negative score further increased the
target-class rates. With PEC, for example, the GenAID and
CommonAccent target-class rates increased from 49.48\% and 73.60\%
with the positive score alone to 50.47\% and 74.42\% with
$0.5\Vec{s}_{\rm all}+\Vec{s}_{\rm pos}
-0.5\Vec{s}_{\rm neg}$, and further to 51.17\% and 76.40\% with
$\Vec{s}_{\rm all}+\Vec{s}_{\rm pos}-\Vec{s}_{\rm neg}$.
A similar tendency was observed without PEC, indicating that
explicitly moving the generated distribution away from the
non-target-accent distribution provides additional accent-steering
capability beyond positive-only steering.

On the other hand, excessively strong guidance tended to degrade
other aspects of the converted speech. For example, increasing the
guidance from
$0.5\Vec{s}_{\rm all}+\Vec{s}_{\rm pos}
-0.5\Vec{s}_{\rm neg}$ to
$\Vec{s}_{\rm all}+\Vec{s}_{\rm pos}-\Vec{s}_{\rm neg}$
increased the target-class rates but decreased UTMOS from 3.80 to
3.72, while also resulting in slightly lower speaker-similarity
scores and a slightly higher CER. 
These results demonstrate that excessively strong DRG can lead to
a trade-off between the strength of accent conversion and the
preservation of other speech characteristics.

PEC provided a complementary representation-level control mechanism.
For example, with
$0.5\Vec{s}_{\rm all}+\Vec{s}_{\rm pos}
-0.5\Vec{s}_{\rm neg}$, applying PEC increased the CommonAccent
target-class rate from 69.41\% to 74.42\% and AECS from 0.8943 to
0.9159.
These results indicate that modifying the phonetic
conditioning representation toward the target accent complements the
distribution-level steering provided by DRG.

At the same time, the improvements in accent-related measures obtained
with PEC were accompanied by degradation in some other measures.
This indicates that stronger modification of the phonetic conditioning
representation does not necessarily improve all aspects of the
converted speech simultaneously.
One possible explanation is that the phonetic embeddings do not
perfectly disentangle accent-related information from fine-grained
linguistic information. Consequently, PEC may modify not only
accent-related characteristics but also phonetic details that are
useful for accurate speech reconstruction, potentially affecting
speech quality and intelligibility. However, the present experiments
do not directly establish that loss of such phonetic information is
the cause of the observed degradation.

Another possible factor is the representation shift between the
original and PEC-converted phonetic embeddings. As described in
\refsubsec{sequential_training}, during score-network training we
randomly interpolate between the original and PEC-converted phonetic
embeddings so that the score networks are exposed to a continuum of
intermediate representations. This procedure is intended to improve
robustness to representation changes introduced by PEC. Nevertheless,
the results suggest that the current system still exhibits a practical
trade-off among accent modification, speech quality, and
intelligibility. More flexible control of the degree of phonetic
representation modification and phonetic representations that better
disentangle accent-related and linguistic information are promising
directions for mitigating this trade-off.

\begin{figure*}[t]
\centering
\includegraphics[width=.9\textwidth]{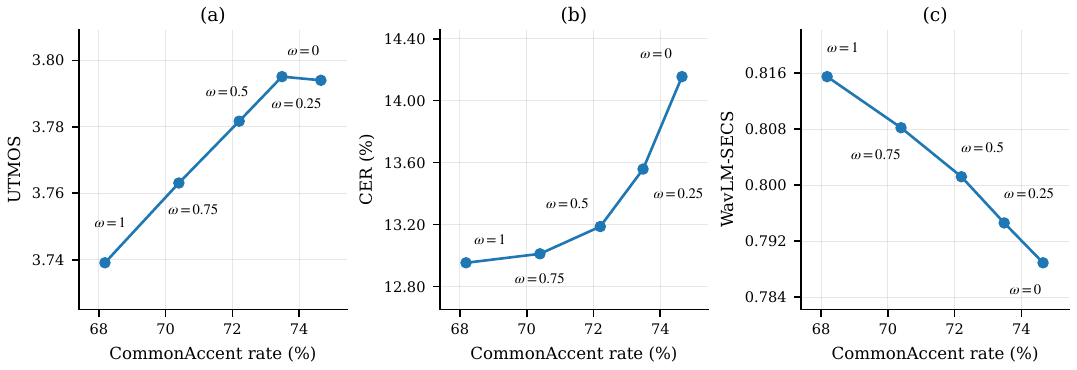}
\caption{{
Relationships between the CommonAccent target-class rate
and (a) UTMOS, (b) CER, and (c) WavLM-SECS for different values
of $\omega$.
The DRG parameters were fixed at $(\eta,\gamma)=(0.5,0.5)$.
The settings $\omega=0$ and $\omega=1$ correspond to fully
applying PEC and disabling PEC, respectively.}}
\label{fig:pec_tradeoff}
\end{figure*}

{
To further investigate these trade-offs, we varied the
mixing coefficient $\omega$ introduced in
\refsubsec{sequential_training} at inference time,
while fixing the DRG parameters to
$(\eta,\gamma)=(0.5,0.5)$.
Specifically, we evaluated five settings,
$\omega \in \{0,0.25,0.5,0.75,1\}$,
where $\omega=0$ corresponds to using the fully
PEC-converted phonetic embeddings and $\omega=1$
corresponds to disabling PEC.
Fig.~\ref{fig:pec_tradeoff} shows the relationships
between the CommonAccent target-class rate and
UTMOS, CER, and WavLM-SECS.
As the contribution of the PEC-converted embeddings
increased, the CommonAccent target-class rate
increased monotonically from 68.18\% to 74.65\%.
Similar monotonic improvements were also observed in the
GenAID target-class rate and AECS.
Meanwhile, CER increased from 12.95\% to 14.16\%,
and WavLM-SECS decreased from 0.816 to 0.789.
In contrast, UTMOS generally improved with increasing
contributions from the PEC-converted embeddings.
These results quantitatively demonstrate the trade-offs
between accent conversion strength, linguistic content
preservation, and speaker identity preservation.
They also indicate that the mixing coefficient
provides a means of controlling these trade-offs
at inference time.
For example, setting $\omega=0.25$ reduced CER
from 14.16\% to 13.56\% while maintaining
nearly the same UTMOS and retaining most of the
improvement in target-accent recognition.
}

Based on the overall trade-off, we use
$0.5\Vec{s}_{\rm all}+\Vec{s}_{\rm pos}
-0.5\Vec{s}_{\rm neg}$
as the default DRG setting in the subsequent comparisons with
baseline methods and subjective evaluations.

\begin{table*}[t]
\caption{Ablation study on density ratio guidance (DRG) and phonetic
embedding conversion (PEC). Results are averaged over all 1,716 test
utterances from the 13 source speakers. Higher is better except for CER.}
\label{tab:ablation_drg_pec}
\centering
\begin{adjustbox}{max width=\textwidth}
\begin{tabular}{llccccccc}
\toprule
\multirow{2}{*}{PEC} &
\multirow{2}{*}{Score-combination rule} &
\multirow{2}{*}{UTMOS$\uparrow$} &
\multirow{2}{*}{\begin{tabular}[c]{@{}c@{}}Resemblyzer\\SECS$\uparrow$\end{tabular}} &
\multirow{2}{*}{\begin{tabular}[c]{@{}c@{}}WavLM\\SECS$\uparrow$\end{tabular}} &
\multicolumn{2}{c}{GenAID} &
\multirow{2}{*}{\begin{tabular}[c]{@{}c@{}}CommonAccent\\Target-class (\%)$\uparrow$\end{tabular}} &
\multirow{2}{*}{CER (\%)$\downarrow$} \\
& & & & &
AECS$\uparrow$ &
Target-class (\%)$\uparrow$ &
& \\
\midrule

\multirow{5}{*}{No}
& $\Vec{s}_{\rm all}$
& 3.522 & 0.868 & 0.949 & 0.770 & 19.58 & 21.91 & 10.43 \\
& $\Vec{s}_{\rm pos}$
& 3.762 & 0.680 & 0.819 & 0.893 & 48.31 & 68.42 & 12.87 \\
& $0.2\Vec{s}_{\rm all}+\Vec{s}_{\rm pos}-0.2\Vec{s}_{\rm neg}$
& 3.758 & 0.679 & 0.817 & 0.894 & 48.72 & 69.23 & 12.83 \\
& $0.5\Vec{s}_{\rm all}+\Vec{s}_{\rm pos}-0.5\Vec{s}_{\rm neg}$
& 3.736 & 0.677 & 0.815 & 0.894 & 48.43 & 69.41 & 12.80 \\
& $\Vec{s}_{\rm all}+\Vec{s}_{\rm pos}-\Vec{s}_{\rm neg}$
& 3.665 & 0.675 & 0.814 & 0.895 & 49.77 & 71.33 & 13.01 \\
\midrule

\multirow{5}{*}{Yes}
& $\Vec{s}_{\rm all}$
& 3.520 & 0.860 & 0.945 & 0.773 & 18.82 & 21.80 & 11.75 \\
& $\Vec{s}_{\rm pos}$
& 3.817 & 0.675 & 0.791 & 0.915 & 49.48 & 73.60 & 14.05 \\
& $0.2\Vec{s}_{\rm all}+\Vec{s}_{\rm pos}-0.2\Vec{s}_{\rm neg}$
& 3.813 & 0.674 & 0.791 & 0.915 & 49.48 & 74.30 & 14.13 \\
& $0.5\Vec{s}_{\rm all}+\Vec{s}_{\rm pos}-0.5\Vec{s}_{\rm neg}$
& 3.795 & 0.672 & 0.789 & 0.916 & 50.47 & 74.42 & 14.03 \\
& $\Vec{s}_{\rm all}+\Vec{s}_{\rm pos}-\Vec{s}_{\rm neg}$
& 3.717 & 0.669 & 0.788 & 0.915 & 51.17 & 76.40 & 14.30 \\
\bottomrule
\end{tabular}
\end{adjustbox}
\end{table*}

\smallskip
\noindent{\bf Effect of PEC-aware score-network training:}~
We next examined the effect of incorporating the output of the
pretrained PEC module into the conditioning representation used
during score-network training as part of the sequential training
procedure described in \refsubsec{sequential_training}.
We compared two conditions that differed only in the conditioning
representation used during score-network training.
In the \textit{Original-embedding training} condition, the score
networks were trained using only the original phonetic embeddings
before PEC, whereas the converted phonetic embeddings produced by
the PEC module were used at inference time.
In the \textit{Mixed-embedding training} condition, which corresponds
to the training procedure used in AccentGrad, the PEC module was
first trained and fixed, and the conditioning representation for
each training utterance was constructed by randomly interpolating
between the original and PEC-converted phonetic embeddings as
described in \refsubsec{sequential_training}.
All other model architectures, training data, and experimental
settings were kept identical.

Table~\ref{tab:ablation_sequential} shows the results.
Mixed-embedding training improved UTMOS from 3.72 to 3.80,
SECS from 0.650 to 0.672, WavLM-SECS from 0.781 to 0.789,
and AECS from 0.910 to 0.916, while maintaining a similar
CommonAccent target-class rate (74.36\% vs.\ 74.42\%).
On the other hand, the GenAID target-class rate decreased from
59.73\% to 50.47\%, and CER slightly increased from 13.73\%
to 14.03\%. Thus, mixed-embedding training did not uniformly
improve all evaluation measures, but improved speech quality and
speaker-similarity measures while maintaining comparable
target-accent recognition according to CommonAccent.
These results suggest that exposing the score networks during
training to both the original and PEC-converted phonetic
representations can improve their robustness to PEC-induced
representation changes in some aspects, although its effect
depends on the evaluation criterion.

\begin{table*}[t]
\caption{Ablation of the conditioning representation used during
score-network training.
{The mixed-embedding training condition corresponds to the
sequential training strategy described in Section~IV-D.}}
\label{tab:ablation_sequential}
\centering
\begin{adjustbox}{max width=\textwidth}
\begin{tabular}{lccccccc}
\toprule
\multirow{2}{*}{Training input} &
\multirow{2}{*}{UTMOS$\uparrow$} &
\multirow{2}{*}{\begin{tabular}[c]{@{}c@{}}Resemblyzer\\SECS$\uparrow$\end{tabular}} &
\multirow{2}{*}{\begin{tabular}[c]{@{}c@{}}WavLM\\SECS$\uparrow$\end{tabular}} &
\multicolumn{2}{c}{GenAID} &
\multirow{2}{*}{\begin{tabular}[c]{@{}c@{}}CommonAccent\\Target-class (\%)$\uparrow$\end{tabular}} &
\multirow{2}{*}{CER (\%)$\downarrow$} \\
& & & &
AECS$\uparrow$ &
Target-class (\%)$\uparrow$ &
& \\
\midrule

{Original-embedding training}
& 3.718 & 0.650 & 0.781 & 0.910 & 59.73 & 74.36 & 13.73 \\
{Mixed-embedding training}
& 3.795 & 0.672 & 0.789 & 0.916 & 50.47 & 74.42 & 14.03 \\
\bottomrule
\end{tabular}
\end{adjustbox}
\end{table*}

\smallskip
\noindent{\bf Effect of latent-space diffusion:}~
Finally, we examined the effect of performing diffusion modeling in
the latent space. For this purpose, we compared the proposed
latent-space configuration with a mel-space variant in which the
diffusion model directly generated mel-spectrograms without using the
latent autoencoder. The remaining experimental conditions were kept
as consistent as possible between the two systems.
The latent-space system substantially improved UTMOS from 3.60
to 3.80. At the same time, the two systems achieved similar
CommonAccent target-class rates (73.43\% and 74.42\%), while the
mel-space system obtained a higher GenAID target-class rate
(55.39\% vs. 50.47\%). 
These results indicate that latent-space diffusion provides a clear
advantage in speech quality while retaining strong accent-conversion
capability. This result supports the use of a compact latent
representation as the generation space rather than directly modeling
high-dimensional mel-spectrograms.

\begin{table*}[t]
\caption{Comparison between mel-spectrogram-space and latent-space
diffusion under the default DRG setting with PEC.}
\label{tab:ablation_latent}
\centering
\begin{adjustbox}{max width=\textwidth}
\begin{tabular}{lccccccc}
\toprule
\multirow{2}{*}{Diffusion space} &
\multirow{2}{*}{UTMOS$\uparrow$} &
\multirow{2}{*}{\begin{tabular}[c]{@{}c@{}}Resemblyzer\\SECS$\uparrow$\end{tabular}} &
\multirow{2}{*}{\begin{tabular}[c]{@{}c@{}}WavLM\\SECS$\uparrow$\end{tabular}} &
\multicolumn{2}{c}{GenAID} &
\multirow{2}{*}{\begin{tabular}[c]{@{}c@{}}CommonAccent\\Target-class (\%)$\uparrow$\end{tabular}} &
\multirow{2}{*}{CER (\%)$\downarrow$} \\
& & & &
AECS$\uparrow$ &
Target-class (\%)$\uparrow$ &
& \\
\midrule

Mel spectrogram
& 3.601 & 0.681 & 0.780 & 0.938 & 55.39 & 73.43 & 13.46 \\
Latent space
& 3.795 & 0.672 & 0.789 & 0.916 & 50.47 & 74.42 & 14.03 \\
\bottomrule
\end{tabular}
\end{adjustbox}
\end{table*}

\subsection{Comparison with Classifier-Free Guidance}
\label{subsec:cfg}

We next compared the proposed DRG with a classifier-free-guidance
(CFG)-based alternative. 
The CFG system used a single score network
with the same number of layers and the same dimensionality of the
intermediate representations as each of the three score networks
used for DRG, with the addition of the class-conditioning mechanism
described below.
Unlike DRG, which models the full-data, target-accent, and
non-target-accent distributions using three independently trained
score networks, the CFG system modeled these distributions using a
single class-conditioned score network.

Specifically, the score network was conditioned on a three-class
embedding corresponding to a null condition, the target accent
(positive), and the non-target accent (negative). 
During training, target-accent samples were assigned the positive
condition and non-target-accent samples were assigned the negative
condition. Following the conditioning-dropout strategy used in CFG,
the assigned condition was independently replaced with the null
condition with a probability of 0.5 for each training sample.
Consequently,
the null condition was learned from both target- and non-target-accent
training samples, providing an unconditional score corresponding to
the overall training-data distribution.
The resulting 256-dimensional class embedding was repeated along the
time axis and concatenated with the 512-dimensional intermediate
representation at each layer of the score network.

At inference time, we applied the same score-combination rule as in
DRG. Denoting the outputs of the class-conditioned score network
under the null, positive, and negative conditions by
$\Vec{s}_{\rm null}$, $\Vec{s}_{\rm pos}$, and
$\Vec{s}_{\rm neg}$, respectively, the guided score was computed as
\begin{align}
\Vec{s}_{\rm guided}
=
\eta\Vec{s}_{\rm null}
+(1-\eta+\gamma)\Vec{s}_{\rm pos}
-\gamma\Vec{s}_{\rm neg}.
\end{align}
Thus, $\Vec{s}_{\rm null}$ in CFG plays the role corresponding to
the full-data score $\Vec{s}_{\rm all}$ in DRG.
We evaluated the same coefficient settings as for DRG, thereby
allowing a direct comparison between separately modeling the three
distributions and representing them through class conditioning within
a single shared score network.
All other components and experimental conditions, including the
autoencoder, PEC module, training data, diffusion settings, and
sequential training strategy, were identical between the two systems.

Table~\ref{tab:cfg_drg} compares CFG and DRG using the same
score-combination rules. For CFG, changing the class condition and
the score-combination rule had only a limited effect on the
accent-related measures. The GenAID target-class rate remained
between 20.28\% and 21.62\%, while the CommonAccent target-class
rate remained between 24.88\% and 26.11\%. In contrast, DRG showed
a substantial change when the target-accent score was introduced.
Using the positive score alone increased the GenAID and CommonAccent
target-class rates from 18.82\% and 21.80\% with the full-data score
alone to 49.48\% and 73.60\%, respectively.

Under the default score combination,
$0.5\Vec{s}_{\rm all}+\Vec{s}_{\rm pos}
-0.5\Vec{s}_{\rm neg}$ for DRG and the corresponding combination
using $\Vec{s}_{\rm null}$ for CFG, DRG achieved GenAID and
CommonAccent target-class rates of 50.47\% and 74.42\%,
respectively, compared with 20.40\% and 25.35\% for CFG.
Although CFG obtained higher speaker-similarity scores and a lower
CER, these results should be interpreted together with its
substantially weaker accent conversion.

Overall, these results suggest that, under the present experimental
setting, sharing the score-network parameters across the null,
positive, and negative conditions may not provide the same degree
of separation between the corresponding accent-dependent score
functions as modeling the three distributions independently.
The independently modeled distributions in DRG consequently provided
substantially stronger target-accent steering than the single-network
CFG formulation evaluated here.

\begin{table*}[t]
\caption{Comparison between classifier-free guidance (CFG) and the
proposed density ratio guidance (DRG). Both systems use the same
base score-network architecture and are evaluated with PEC.}
\label{tab:cfg_drg}
\centering
\begin{adjustbox}{max width=\textwidth}
\begin{tabular}{llccccccc}
\toprule
\multirow{2}{*}{Method} &
\multirow{2}{*}{Score-combination rule} &
\multirow{2}{*}{UTMOS$\uparrow$} &
\multirow{2}{*}{\begin{tabular}[c]{@{}c@{}}Resemblyzer\\SECS$\uparrow$\end{tabular}} &
\multirow{2}{*}{\begin{tabular}[c]{@{}c@{}}WavLM\\SECS$\uparrow$\end{tabular}} &
\multicolumn{2}{c}{GenAID} &
\multirow{2}{*}{\begin{tabular}[c]{@{}c@{}}CommonAccent\\Target-class (\%)$\uparrow$\end{tabular}} &
\multirow{2}{*}{CER (\%)$\downarrow$} \\
& & & & &
AECS$\uparrow$ &
Target-class (\%)$\uparrow$ &
& \\
\midrule

\multirow{5}{*}{CFG}
& $\Vec{s}_{\rm null}$
& 3.491 & 0.865 & 0.953 & 0.768 & 21.62 & 24.88 & 12.14 \\
& $\Vec{s}_{\rm pos}$
& 3.496 & 0.865 & 0.953 & 0.768 & 20.57 & 26.11 & 11.97 \\
& $0.2\Vec{s}_{\rm null}+\Vec{s}_{\rm pos}-0.2\Vec{s}_{\rm neg}$
& 3.490 & 0.866 & 0.954 & 0.769 & 21.27 & 24.94 & 12.05 \\
& $0.5\Vec{s}_{\rm null}+\Vec{s}_{\rm pos}-0.5\Vec{s}_{\rm neg}$
& 3.492 & 0.867 & 0.953 & 0.769 & 20.40 & 25.35 & 12.05 \\
& $\Vec{s}_{\rm null}+\Vec{s}_{\rm pos}-\Vec{s}_{\rm neg}$
& 3.497 & 0.866 & 0.953 & 0.768 & 20.28 & 25.76 & 11.97 \\
\midrule

\multirow{5}{*}{DRG}
& $\Vec{s}_{\rm all}$
& 3.520 & 0.860 & 0.945 & 0.773 & 18.82 & 21.80 & 11.75 \\
& $\Vec{s}_{\rm pos}$
& 3.817 & 0.675 & 0.791 & 0.915 & 49.480 & 73.60 & 14.05 \\
& $0.2\Vec{s}_{\rm all}+\Vec{s}_{\rm pos}-0.2\Vec{s}_{\rm neg}$
& 3.813 & 0.674 & 0.791 & 0.915 & 49.48 & 74.30 & 14.13 \\
& $0.5\Vec{s}_{\rm all}+\Vec{s}_{\rm pos}-0.5\Vec{s}_{\rm neg}$
& 3.795 & 0.672 & 0.789 & 0.916 & 50.47 & 74.42 & 14.03 \\
& $\Vec{s}_{\rm all}+\Vec{s}_{\rm pos}-\Vec{s}_{\rm neg}$
& 3.717 & 0.669 & 0.788 & 0.915 & 51.17 & 76.40 & 14.30 \\
\bottomrule
\end{tabular}
\end{adjustbox}
\end{table*}

\subsection{Comparison with Existing Methods}

We next compared AccentGrad with the existing methods described in
Section~V-C on the main non-American-to-American conversion task.
For Cascade, STG, Vevo, and Seed-VC, we used \texttt{bdl}, \texttt{clb}, and \texttt{slt} from
the CMU ARCTIC database as the American target speakers. These three
speakers were selected because the official recipes provided by the
authors of the Cascade and STG baselines were available for these
target speakers. We followed these official recipes and used the
same target-speaker set for Vevo and Seed-VC to maintain consistent
target-speaker conditions across the baseline methods.
{
For both Vevo and Seed-VC, we used the same fixed
reference utterance (\texttt{arctic\_b0408.wav})
for each target speaker, selected as the first
utterance in lexicographic filename order from
the test set.
For Vevo, this utterance was used as the style
reference, while the input utterance itself was
used as the timbre reference.
For Seed-VC, style conversion was enabled, and
the target reference utterance was used to transfer
both accent and speaker characteristics.
}

For each input utterance, each baseline method generated three
converted utterances, one for each of the three American target
speakers. Thus, the results for each baseline method were averaged
over 5,148 converted utterances, corresponding to all combinations
of the 1,716 input utterances and the three target speakers.
In contrast, AccentGrad does not require a target-speaker reference
and generates a single converted utterance for each input utterance;
its results were therefore averaged over 1,716 converted utterances.

For Cascade, STG, and Vevo, the target speaker provides the target
accent characteristics, while the systems are intended to preserve
the identity of the source speaker. Seed-VC differs in this respect:
it is designed to reproduce the speaker characteristics of the
target reference together with other speech attributes. Therefore,
the source-speaker similarity scores of Seed-VC are reported for
completeness but should not be interpreted in the same manner as
those of the other methods.

Table~\ref{tab:baseline_comparison} summarizes the objective
evaluation results. Compared with the parallel-data-based Cascade
and STG baselines, AccentGrad achieved substantially higher UTMOS,
SECS, WavLM-SECS, and AECS, while also achieving considerably lower
CER. Regarding accent conversion, AccentGrad achieved a CommonAccent
target-class rate of 74.42\%, compared with 65.05\% for Cascade and
24.26\% for STG. 
Although Cascade obtained a higher GenAID
target-class rate than AccentGrad (58.47\% vs.\ 50.47\%), it
showed substantially lower UTMOS (2.60 vs.\ 3.80) and higher CER
(28.54\% vs.\ 14.03\%). Thus, its higher GenAID target-class rate
did not translate into an overall advantage across the other
evaluation criteria.

Vevo showed particularly strong performance among the existing AC
methods. AccentGrad and Vevo achieved similar target-accent
recognition rates: the GenAID target-class rates were 50.47\% and
48.72\%, respectively, while the CommonAccent target-class rates
were 74.42\% and 75.45\%. 
AccentGrad obtained a higher UTMOS score
(3.80 vs.\ 3.70), whereas Vevo achieved a slightly higher AECS
(0.927 vs.\ 0.916) and higher source-speaker similarity according
to both SECS (0.863 vs.\ 0.672) and WavLM-SECS
(0.863 vs.\ 0.789).
Their CERs were also similar (14.03\% and
13.57\%). These results indicate that AccentGrad achieves
target-accent conversion performance comparable to Vevo, with a
different trade-off between speech quality and source-speaker
similarity.

Seed-VC achieved the highest UTMOS score (3.98) and strong
target-accent recognition rates of 69.41\% with GenAID and 82.67\%
with CommonAccent. These results demonstrate that a modern
reference-based zero-shot VC system can effectively transfer accent
characteristics together with other attributes of the reference
speech. However, unlike AccentGrad, Cascade, STG, and Vevo, Seed-VC
is designed to reproduce the identity of the target reference
speaker rather than preserve that of the source speaker. Its lower
source-speaker SECS and WavLM-SECS values should therefore not be
interpreted as a direct disadvantage in speaker preservation, since
source-speaker preservation is not its conversion objective.

Overall, AccentGrad substantially outperformed the parallel-data-based
Cascade and STG baselines in speech quality, source-speaker similarity,
and intelligibility, while achieving accent-conversion performance
comparable to the strong non-parallel Vevo baseline. The comparison
with Seed-VC further highlights the distinction between reference-based
transfer of multiple speech attributes and reference-free control of
accent while preserving source-speaker identity.

\begin{table*}[t]
\caption{Objective comparison with existing methods for
non-American-to-American accent conversion. AccentGrad results are
averaged over 1,716 converted utterances. The results for each
baseline method are averaged over 5,148 converted utterances
corresponding to all combinations of the 1,716 input utterances and
three American target speakers (\texttt{bdl}, \texttt{clb}, and \texttt{slt}).}
\label{tab:baseline_comparison}
\centering
\begin{adjustbox}{max width=\textwidth}
\begin{tabular}{lccccccc}
\toprule
\multirow{2}{*}{Method} &
\multirow{2}{*}{UTMOS$\uparrow$} &
\multirow{2}{*}{\begin{tabular}[c]{@{}c@{}}Resemblyzer\\SECS$\uparrow$\end{tabular}} &
\multirow{2}{*}{\begin{tabular}[c]{@{}c@{}}WavLM\\SECS$\uparrow$\end{tabular}} &
\multicolumn{2}{c}{GenAID} &
\multirow{2}{*}{\begin{tabular}[c]{@{}c@{}}CommonAccent\\Target-class (\%)$\uparrow$\end{tabular}} &
\multirow{2}{*}{CER (\%)$\downarrow$} \\
& & & &
AECS$\uparrow$ &
Target-class (\%)$\uparrow$ &
& \\
\midrule
AccentGrad
& 3.795 & 0.672 & 0.789 & 0.916 & 50.47 & 74.42 & 14.03 \\
Cascade
& 2.596 & 0.546 & 0.618 & 0.885 & 58.47 & 65.05 & 28.54 \\
STG
& 3.343 & 0.594 & 0.737 & 0.791 & 18.05 & 24.26 & 23.55 \\
Vevo
& 3.705 & 0.863 & 0.863 & 0.927 & 48.72 & 75.45 & 13.57 \\
Seed-VC
& 3.980 & 0.531 & 0.516 & 0.923 & 69.41 & 82.67 & 12.80 \\
\bottomrule
\end{tabular}
\end{adjustbox}
\end{table*}

\begin{table*}[t]
\caption{Objective accent-related measures for natural American and
non-American speech. For both accent classifiers, the target-class
rate denotes the percentage of utterances classified as American.}
\label{tab:natural_reference}
\centering
\begin{adjustbox}{max width=\textwidth}
\begin{tabular}{lccc}
\toprule
\multirow{2}{*}{Speech} &
\multicolumn{2}{c}{GenAID} &
\multirow{2}{*}{\begin{tabular}[c]{@{}c@{}}CommonAccent\\Target-class (\%)$\uparrow$\end{tabular}} \\
&
AECS$\uparrow$ &
Target-class (\%)$\uparrow$ &
\\
\midrule
Natural American
& 0.983 & 42.71 & 88.95 \\
Natural Non-American
& 0.797 & 26.96 & 30.03 \\
\bottomrule
\end{tabular}
\end{adjustbox}
\end{table*}

\smallskip
\noindent{\bf Comparison with natural-speech references:}~
To provide reference values for interpreting the accent-related
objective measures, Table~\ref{tab:natural_reference} shows the
corresponding results for natural American and non-American speech.
Natural American speech achieved an AECS of 0.9833 and a
CommonAccent target-class rate of 88.95\%, whereas the corresponding
values for natural non-American speech were 0.7967 and 30.03\%,
respectively. For AccentGrad, these values were 0.9159 and 74.42\%,
indicating that 
the converted speech shifted substantially from the natural
non-American reference values toward the natural American
reference values according to both measures.

In contrast, the GenAID target-class rates were 42.71\% for natural
American speech and 26.96\% for natural non-American speech, while
AccentGrad achieved 50.47\%. In particular, the fact that the
target-class rate for AccentGrad exceeds that for natural American
speech indicates that the absolute target-class rate of GenAID
should not be interpreted as a direct measure of the degree of
American accentedness. Rather, its hard classification decisions
are influenced by the classifier's label inventory and decision
boundaries. Therefore, the GenAID target-class rate should be
interpreted together with AECS, CommonAccent, and the natural-speech
reference values rather than in isolation.

\begin{table*}[t]
\caption{Prosodic measures for non-American-to-American accent conversion.
The source-to-target (Src.--Tgt.) and converted-to-target (Cvt.--Tgt.)
$F_0$ correlations were computed using natural American speech as the
target-accent reference. $\Delta$ $F_0$ Corr. denotes Cvt.--Tgt. $F_0$ Corr.
minus Src.--Tgt. $F_0$ Corr.}
\label{tab:prosody_comparison}
\centering
\begin{adjustbox}{max width=\textwidth}
\begin{tabular}{lcccccc}
\toprule
Method &
\begin{tabular}[c]{@{}c@{}}Dur.\\Ratio\end{tabular} &
\begin{tabular}[c]{@{}c@{}}Src.--Cvt.\\$F_0$ Corr.$\uparrow$\end{tabular} &
\begin{tabular}[c]{@{}c@{}}$F_0$ RMSE\\(st)$\downarrow$\end{tabular} &
\begin{tabular}[c]{@{}c@{}}Src.--Tgt.\\$F_0$ Corr.\end{tabular} &
\begin{tabular}[c]{@{}c@{}}Cvt.--Tgt.\\$F_0$ Corr.\end{tabular} &
\begin{tabular}[c]{@{}c@{}}$\Delta$ $F_0$\\Corr.\end{tabular} \\
\midrule
AccentGrad & 0.998 & 0.495 & 3.887 & 0.457 & 0.453 & -0.004 \\
Cascade    & 0.790 & 0.045 & 5.787 & 0.454 & 0.228 & -0.227 \\
STG        & 0.780 & 0.364 & 5.190 & 0.455 & 0.621 &  0.166 \\
Vevo       & 0.937 & 0.375 & 3.006 & 0.457 & 0.457 & -0.000 \\
Seed-VC    & 1.039 & 0.282 & 5.919 & 0.457 & 0.443 & -0.014 \\
\bottomrule
\end{tabular}
\end{adjustbox}
\end{table*}

\smallskip
\noindent{\bf Prosodic characteristics:}~
Table~\ref{tab:prosody_comparison} compares the prosodic
characteristics of the converted speech. AccentGrad achieved a
duration ratio of 0.9982, indicating that it almost exactly preserved
the duration of the source speech. It also yielded the highest
source-to-converted $F_0$ correlation among the compared methods,
whereas Vevo achieved the lowest $F_0$ RMSE. These results suggest
that AccentGrad largely preserves the temporal and $F_0$ characteristics
of the source speech while modifying its accent.

The comparison with natural target-accent speech reveals different
behaviors among the methods. STG substantially increased the
converted-to-target $F_0$ correlation relative to the source-to-target
correlation, resulting in a $\Delta F_0$ correlation of 0.1655.
In contrast, AccentGrad and Vevo produced only small changes
(-0.0041 and -0.0001, respectively), while Cascade and Seed-VC
showed decreases. Thus, the methods differ considerably in the
extent to which they modify $F_0$ patterns toward those observed in
natural target-accent speech.

Importantly, these $F_0$-based measures characterize only one aspect
of accent-related prosody and should not be interpreted as direct
measures of overall accent-conversion performance. In particular,
AccentGrad achieved strong accent-conversion scores in the
classifier- and embedding-based evaluations despite largely
preserving the source $F_0$ contour. 
This suggests that the accent
modification achieved by AccentGrad cannot be explained solely
by global $F_0$-contour transformation and is likely to involve
other acoustic and pronunciation-related characteristics.

\subsection{Conversion to Different Target Accents}

\begin{table*}[t]
\caption{Objective comparison for American-to-Indian and
American-to-Scottish accent conversion.}
\label{tab:different_target_accents}
\centering
\begin{adjustbox}{max width=\textwidth}
\begin{tabular}{llccccccc}
\toprule
\multirow{2}{*}{Target accent} &
\multirow{2}{*}{Method} &
\multirow{2}{*}{UTMOS$\uparrow$} &
\multirow{2}{*}{\begin{tabular}[c]{@{}c@{}}Resemblyzer\\SECS$\uparrow$\end{tabular}} &
\multirow{2}{*}{\begin{tabular}[c]{@{}c@{}}WavLM\\SECS$\uparrow$\end{tabular}} &
\multicolumn{2}{c}{GenAID} &
\multirow{2}{*}{\begin{tabular}[c]{@{}c@{}}CommonAccent\\Target-class (\%)$\uparrow$\end{tabular}} &
\multirow{2}{*}{CER (\%)$\downarrow$} \\
& & & & &
AECS$\uparrow$ &
Target-class (\%)$\uparrow$ &
& \\
\midrule

\multirow{3}{*}{Indian}
& AccentGrad & 3.637 & 0.710 & 0.578 & 0.932 & 80.18 & 79.04 & 4.23 \\
& Vevo       & 3.921 & 0.875 & 0.872 & 0.816 &  5.48 & 13.60 & 3.45 \\
& Seed-VC    & 3.743 & 0.535 & 0.585 & 0.829 &  5.66 &  4.51 & 5.26 \\
\midrule

\multirow{3}{*}{Scottish}
& AccentGrad & 3.665 & 0.733 & 0.708 & 0.898 & 28.13 & 27.34 & 4.81 \\
& Vevo       & 3.984 & 0.890 & 0.944 & 0.772 &  0.14 &  0.40 & 2.99 \\
& Seed-VC    & 3.940 & 0.543 & 0.638 & 0.778 &  0.37 &  0.43 & 4.66 \\
\bottomrule
\end{tabular}
\end{adjustbox}
\end{table*}

The main experiments in Section~V-F evaluated AccentGrad primarily
with American English as the target accent. To investigate whether
the effectiveness of the proposed framework generalizes to other
target accents, particularly those represented by fewer training
speakers, we further evaluated American-to-Indian and
American-to-Scottish accent conversion.
Table~\ref{tab:different_target_accents} compares AccentGrad with
Vevo and Seed-VC under these two conditions.

Interestingly, a substantially different tendency was observed
when Indian English was used as the target accent. AccentGrad
achieved GenAID and CommonAccent target-class rates of 80.18\%
and 79.04\%, respectively, whereas those of Vevo were 5.48\%
and 13.60\%, and those of Seed-VC were 5.66\% and 4.51\%.
For reference, natural Indian speech achieved target-class rates
of 91.71\% with GenAID and 74.52\% with CommonAccent.
Thus, the target-class rates obtained by AccentGrad approached
the natural-Indian reference level according to GenAID and even
slightly exceeded it according to CommonAccent, whereas those
of Vevo and Seed-VC remained substantially lower.
AccentGrad also achieved the highest AECS of 0.9319.
Although Vevo achieved higher UTMOS and source-speaker similarity
and a lower CER, the accent-related measures consistently showed
substantially stronger conversion toward the specified Indian
accent with AccentGrad.

A similar contrast was observed for American-to-Scottish
conversion. AccentGrad achieved GenAID and CommonAccent
target-class rates of 28.13\% and 27.34\%, respectively,
whereas the corresponding rates remained below 1\% for both
Vevo and Seed-VC. AccentGrad also achieved a substantially
higher AECS than the two baselines. Although the absolute
target-class rates for Scottish English were lower than those
for Indian English, natural Scottish speech itself yielded
target-class rates of only 46.41\% with GenAID and 35.80\%
with CommonAccent, indicating that the absolute values should
not be directly compared across target accents.

Notably, the advantage of AccentGrad over the reference-based
baselines in the accent-related measures became much more
pronounced for the Indian and Scottish target accents than for
the American target accent examined in Section~V-F. This result
suggests that the explicit accent control provided by DRG and
PEC may offer an advantage when adapting the conversion system
to different target accents, compared with methods in which
accent transfer is mediated by target-speaker reference information
and/or learned representation factorization. While further
evaluation with a broader range of accents is required to establish
the generality of this observation, these results demonstrate that
AccentGrad is not restricted to conversion toward American English
and can effectively steer speech toward multiple specified target
accents. 
These observations also reinforce the importance of interpreting
embedding- and classifier-based accent measures jointly rather
than treating their absolute values as direct measures of the
degree of target accentedness.

\subsection{Computational Efficiency}

\begin{table}[t]
\centering
\caption{Computational efficiency of the evaluated methods.
All measurements were obtained on a single NVIDIA A100-SXM4-80GB GPU.}
\label{tab:computational_efficiency}
\begin{adjustbox}{max width=\columnwidth}
\begin{tabular}{lrrrr}
\hline
Method
& RTF
& Time (s)
& Memory (MB)
& Params. (M) \\
\hline
LatentVoiceGrad
& 0.0399 & 0.154 & 1128 & 108 \\
AccentGrad (DRG)
& 0.0747 & 0.288 & 3343 & 272 \\
AccentGrad (CFG)
& 0.0417 & 0.161 & 1285 & 129 \\
Vevo
& 0.7859 & 3.033 & 6356 & 1493 \\
Seed-VC
& 0.6454 & 2.491 & 3231 & 552 \\
\hline
\end{tabular}
\end{adjustbox}
\end{table}

We further evaluated the computational efficiency of AccentGrad
and the compared methods in terms of real-time factor (RTF),
average inference time per utterance, peak GPU memory usage,
and number of model parameters. All methods were evaluated on
a single NVIDIA A100-SXM4-80GB GPU. The results are summarized
in Table~\ref{tab:computational_efficiency}. RTF was computed as
the inference time divided by the duration of the generated
speech, with a lower value indicating faster inference.

AccentGrad achieved an RTF of 0.0747, corresponding to an
average inference time of 0.288~s per utterance.
To quantify the computational overhead introduced by DRG,
we additionally evaluated the original LatentVoiceGrad under
the same benchmarking conditions. LatentVoiceGrad achieved an
RTF of 0.0399, corresponding to an average inference time of
0.154~s per utterance.
{
Although DRG requires three score-network evaluations at each
diffusion step, the measured end-to-end RTF of AccentGrad
was only approximately 1.9 times that of LatentVoiceGrad.
This is because other operations in the conversion pipeline,
such as phonetic feature extraction, latent encoding, and
waveform generation, do not need to be repeated for each
score-network evaluation.
} 

Although CFG was faster than DRG, with an RTF of 0.0417,
DRG incurs additional inference-time computation because it
evaluates separately trained score networks for the full-data,
positive, and negative distributions. In contrast, CFG uses a
single shared class-conditioned score network. The CFG score
network used the same dimensionality of intermediate
representations as each individual DRG score network, with an
additional 256-dimensional class-conditioning representation
concatenated with the intermediate representation at each layer.
The total parameter counts of DRG and CFG were 272~M and
129~M, respectively, and their peak GPU memory usages were
3.34~GB and 1.29~GB, respectively. Thus, the use of three
independently trained score networks introduces a clear
model-size and memory overhead in addition to the increased
inference time. As shown in Section~\ref{subsec:cfg}, however,
this additional computational cost was accompanied by
substantially stronger target-accent steering with DRG.

Compared with the modern VC baselines, AccentGrad required
substantially less inference time under our evaluation setup.
Its RTF of 0.0747 was considerably lower than those of Vevo
(0.7859) and Seed-VC (0.6454). Its peak GPU memory usage
(3.34~GB) was also substantially lower than that of Vevo
(6.36~GB), although it was slightly higher than that of
Seed-VC (3.23~GB). In terms of model size, AccentGrad
(272.0~M parameters) was smaller than both Vevo
(1492.7~M) and Seed-VC (552.4~M). These results indicate
that, although DRG introduces a clear computational overhead
relative to LatentVoiceGrad and the single-network CFG
alternative, its inference-time and model-size requirements
remain below those of the two modern VC baselines evaluated
here.

It should be noted that an RTF below 1 indicates
faster-than-real-time processing in terms of overall computational
throughput, but does not by itself imply low-latency streaming
operation. AccentGrad processes an utterance offline and was
not designed as a causal streaming system. Therefore, the
results in Table~\ref{tab:computational_efficiency} should be
interpreted as measures of inference efficiency rather than
streaming latency.

For reference, we also estimated the training time of the three
score networks from the timestamps of periodically saved checkpoints.
Training for 1,000 epochs required approximately 171, 35, and
111 hours for the full-data, positive-accent, and negative-accent
score networks, respectively. The three score networks were trained
in parallel using three NVIDIA A100-SXM4-80GB GPUs, resulting in an
overall wall-clock time of approximately 7.1 days for score-network
training.

\subsection{Subjective Evaluation}
\label{subsec:subjective}

\subsubsection{Listening Test Setup}

We conducted subjective listening tests to evaluate American
accentedness, speech quality, and speaker similarity. American
accentedness and speech quality were evaluated jointly, whereas
speaker similarity was evaluated in a separate listening test.

Nine listeners participated in the American-accentedness and
speech-quality evaluation. Before the main evaluation, listeners
completed a short preliminary accent-identification test using three
natural speech samples: one American-English sample (\texttt{clb})
and two non-American-English samples (\texttt{awb} and \texttt{aba}).
For each sample, listeners were asked to judge whether the speaker
sounded American or non-American. For the subsequent analysis, we
retained ratings only from listeners who correctly identified the
American sample as American and at least one of the two non-American
samples as non-American. Seven of the nine listeners satisfied this
criterion and were included in the analysis. 
{
Each of the seven retained listeners evaluated ten speech
samples per method, resulting in a total of 70 valid
ratings for each method.
}
{
While this preliminary test provides a basic assessment
of the ability to distinguish American from non-American
speech, it does not ensure familiarity with individual
source accents or sensitivity to subtle residual
source-accent characteristics.
}

In the main evaluation, listeners rated each speech sample in terms
of American accentedness and speech quality. American accentedness
was evaluated on a five-point scale: 1 (not at all American-accented),
2 (slightly American-accented), 3 (unsure/cannot tell),
4 (moderately American-accented), and 5 (strongly American-accented).
Listeners were instructed to focus specifically on the perceived
accent rather than speaker identity. Speech quality was evaluated on
a five-point scale from 1 (bad) to 5 (excellent), considering the
overall naturalness and audio quality of the speech.

{
Nine listeners participated in the speaker-similarity
evaluation.
After excluding the different-speaker control trials,
a total of 405 valid ratings were obtained, with
100--104 ratings per method.
}
Speaker
similarity was evaluated using pairs of reference and test utterances.
A natural utterance from the source speaker was presented as the
reference, together with a converted utterance as the test sample.
Listeners were instructed to focus primarily on speaker
characteristics rather than accent or audio quality and to judge how
likely the reference and test utterances were produced by the same
speaker. A four-point scale was used: 1 (different, sure),
2 (different, not sure), 3 (same, not sure), and 4 (same, sure).

For both listening tests, the speech samples and their presentation
order were pseudo-randomly determined using the evaluator ID as a
seed. Listeners were allowed to replay the samples as many times as
needed and were instructed to perform the evaluation in a quiet
environment, using headphones or earphones whenever possible. 
{
We report the means and 95\% confidence intervals
computed from listener-level mean ratings.
To assess statistical significance, we performed
two-sided paired $t$-tests on these listener-level
means between AccentGrad and each of the three
conversion baselines.
Holm's correction was applied separately for each
evaluation criterion to account for multiple comparisons,
with a significance level of 0.05.
}

\subsubsection{Results}

\begin{table*}[t]
\centering
\caption{Subjective evaluation results. Values are shown as
means $\pm$ the half-widths of their 95\% confidence intervals.
{
An asterisk indicates a statistically significant difference
from AccentGrad (Holm-adjusted $p < 0.05$).}}
\label{tab:subjective_comparison}
\begin{tabular}{lccc}
\toprule
Method & American Accentedness $\uparrow$ & Speech Quality $\uparrow$ & Speaker Similarity $\uparrow$ \\
\midrule
Natural American & 4.33 $\pm$ 0.45 & 4.29 $\pm$ 0.41 & -- \\
AccentGrad & \textbf{3.77 $\pm$ 0.41} & \textbf{3.40 $\pm$ 0.32} & 2.38 $\pm$ 0.17 \\
Vevo & 3.54 $\pm$ 0.45 & 3.37 $\pm$ 0.47 & \textbf{3.23 $\pm$ 0.16}$^{*}$ \\
SeedVC & 3.36 $\pm$ 0.61 & 3.36 $\pm$ 0.63 & 1.46 $\pm$ 0.19$^{*}$ \\
STG & 2.90 $\pm$ 0.69$^{*}$ & 2.51 $\pm$ 0.59$^{*}$ & 1.46 $\pm$ 0.18$^{*}$ \\
\bottomrule
\end{tabular}
\end{table*}

Table~\ref{tab:subjective_comparison} summarizes the subjective
evaluation results
with their corresponding 95\% confidence intervals.
Natural American speech achieved the highest American-accentedness
score of 4.33, while AccentGrad achieved the highest mean score among
the conversion methods (3.77), followed by Vevo (3.54), Seed-VC
(3.36), and STG (2.90). 
{
The difference between AccentGrad and STG was statistically
significant, whereas no significant differences were found
between AccentGrad and either Vevo or Seed-VC.
}

For speech quality, AccentGrad achieved a mean score of 3.40,
{
with no statistically significant differences from Vevo (3.37) or Seed-VC (3.36).
}
STG obtained a { significantly} lower mean score of 2.51. 
Natural American speech achieved a
higher score of 4.29, indicating that there remains room for
improvement in the perceptual quality of the converted speech.

In terms of speaker similarity, Vevo achieved the highest mean score
of 3.23 among the conversion methods, 
{
significantly
outperforming AccentGrad (2.38). AccentGrad, in turn, achieved
significantly higher scores than Seed-VC (1.46) and STG (1.46).
The advantage of Vevo over AccentGrad is 
}
consistent with the
objective speaker-similarity measures showing stronger
source-speaker preservation with Vevo.

{
Overall, AccentGrad achieved the highest mean
American-accentedness score among the evaluated
conversion methods, with no statistically significant
differences from Vevo or Seed-VC in either American
accentedness or speech quality.
However, Vevo achieved significantly higher speaker
similarity than AccentGrad.
}
These results further highlight the
trade-off between target-accent conversion and source-speaker
preservation in the current AccentGrad system.

{
A limitation of the present subjective evaluation
is the relatively small number of listeners.
Further evaluation involving a larger pool of listeners,
including those highly familiar with the individual
accent varieties under investigation, would provide
a more comprehensive assessment of conversion performance.
}

Lastly, samples of the converted speech generated by the proposed 
method can be found on our website\footnote{\url{https://www.kecl.ntt.co.jp/people/kameoka.hirokazu/Demos/accentgrad/}}.

\section{Conclusion}

In this paper, we proposed AccentGrad, a diffusion-based framework
for reference-free accent conversion using non-parallel multi-accent
speech data. AccentGrad combines density ratio guidance (DRG) and
phonetic embedding conversion (PEC) to control accent at two
complementary levels. DRG explicitly steers the reverse diffusion
process toward a target-accent distribution by combining score
functions estimated from full, target-accent, and non-target-accent
speech data, while PEC transforms the phonetic conditioning
representation toward the specified target accent.

Experimental results demonstrated that the combination of DRG and
PEC effectively modifies accent characteristics, 
{
although trade-offs with linguistic content and source-speaker
identity preservation remain}.
Compared with parallel-data-based AC baselines, AccentGrad achieved
better speech quality, source-speaker similarity, and intelligibility,
while providing competitive or stronger accent conversion.
Compared with Vevo, AccentGrad achieved comparable accent-conversion
performance for conversion toward American English, while its
advantage in the accent-related measures became substantially more
pronounced for Indian and Scottish target accents. The comparison
with classifier-free guidance further showed the effectiveness of
explicitly modeling the target- and non-target-accent distributions
with separate score functions. In addition, the experiments
confirmed the benefit of latent-space diffusion in speech quality
{
and showed that, despite the additional computational
overhead of DRG over the single-network alternatives,
AccentGrad achieved substantially lower RTFs than
the evaluated modern VC baselines.
}
{
The ablation studies demonstrated the complementary effects
of DRG and PEC on accent conversion and the benefits of
PEC-aware score-network training and latent-space diffusion
in terms of speech quality.
However, these design choices did not uniformly improve
all evaluation measures, with inconsistent trends across
the two accent classifiers and increases in CER in some
configurations.
The additional analysis further showed that interpolating
between the original and PEC-converted phonetic embeddings
at inference time provides a means of controlling the
trade-offs between accent conversion strength, linguistic
content preservation, and speaker identity preservation.
}

Several limitations remain.
First, although the experiments considered
multiple source speakers and conversion toward American, Indian, and
Scottish accents, the set of target accents remains limited. Evaluation
on a broader range of accents, including accents unseen during
training, is necessary to determine the generality of the proposed
approach. In addition, although multiple speech corpora were used in
the experiments, robustness to recording conditions and acoustic
environments substantially different from those represented in the
training data was not systematically evaluated. Evaluating the proposed
method under more diverse recording and acoustic conditions is therefore
an important direction for future work.
{
Although the experimental evaluation included two
non-diffusion-based AC baselines, Cascade and STG,
both are relatively early approaches.
Further comparisons with more recent non-diffusion-based
AC methods are needed to assess the relative merits
of AccentGrad.
}
{
Another limitation of the present evaluation is that
the evaluation speakers were not held out at the speaker
level.
Evaluating generalization to unseen speakers under
speaker-disjoint conditions remains an important
direction for future work.
}

Second, AccentGrad consists of multiple sequentially trained
modules. Although the training procedure is designed to improve
the robustness of downstream modules to intermediate representations
produced by the preceding fixed modules, errors introduced by upstream
modules may still propagate through the pipeline. Developing more
integrated or jointly optimized architectures is therefore an
important direction for future work.

Third, the experimental results indicate that stronger accent conversion
can involve trade-offs with speech quality, speaker preservation, or
intelligibility, depending on the configuration and target accent.
{
Further improvements in these trade-offs, potentially through
adaptive guidance strength or improved phonetic representations,
remain an important topic.
}

Fourth, although AccentGrad achieved an RTF well below 1 in our
experiments, the present system operates offline and was not designed
for low-latency streaming. Extending AccentGrad to causal or streaming
conversion is another promising direction for future research.
In addition, we have recently been investigating one-step implementations 
of the reverse diffusion process for the VC task 
\cite{Kaneko2024, Kaneko2025, Kaneko2026_meanvoiceflow, Kaneko2026_meanvoiceflow2}, 
and are also exploring whether 
a similar one-step formulation can be applied to AccentGrad to realize 
AC with significantly improved inference efficiency.

Finally, the present evaluation does not separately examine individual
linguistic phenomena underlying accent differences. The current PEC
operates on frame-level continuous phonetic embeddings and is not
designed as an explicit phonological sequence transducer. It may
therefore be better suited to continuous phonetic changes, such as
changes in vowel quality, than to structural phonological changes
requiring segment insertions/deletions or category mergers/splits.
In particular, introducing a distinction that is collapsed in the
source accent may require additional linguistic information that is
not recoverable from the source acoustic representation alone.
Evaluating and explicitly modeling these different types of accent
variation remains an important direction for future work.


\ifCLASSOPTIONcaptionsoff
  \newpage
\fi



\bibliographystyle{IEEEtran}
\bibliography{Kameoka2025IEEETrans_AccentGrad}
%

\end{document}